# Youth Employment Shares and Prime-Age Educational Upgrading in AI-Exposed Occupations in Korea

Jiseon Heo[a]  Myeonghyeon Jang[b,*]

[a] Women Economic Research Institute, Women Enterprise Supporting Center
[b] The Credit Finance Research Institute, The Credit Finance Association of Korea
Seoul, Republic of Korea

## Abstract

In 2016, Korean wage earners aged 35–54 were less likely to hold a tertiary degree than those aged 20–29 (52.5% versus 59.6%). By 2026, the ranking had reversed (71.0% versus 63.4%). We use 20 semiannual waves of Korea's Local Area Labor Force Survey (2016H2–2026H1) to examine what this change means for interpreting youth employment shares in occupations exposed to artificial intelligence (AI). Comparing 2021–2022 with 2023 through the first half of 2026, occupations one standard deviation higher on our baseline AI exposure index saw a 1.08 percentage point larger decline in the youth share. Exact symmetric decomposition shows that changes in prime-age and youth employment contributed −1.19 and +0.11 percentage points, respectively, while the baseline youth headcount estimate was +0.42 log points (95% confidence interval: −3.46 to +4.30). Prime-age employment also made the larger estimated contribution under alternative exposure measures. Holding occupational wage-employment probabilities at their 2018–2019 levels, changes in sex and age composition alone predict a negative prime-age employment gradient (−0.33 log points). Including attained education reverses its sign (+5.66) and reproduces 71% of the observed prime-age gradient under the baseline index; with teleworkability included, this fraction ranges from 12% to 53% across measures. Korea's experience shows how changes in the educational profile of established workers can shape the interpretation of falling youth employment shares.

* Corresponding author Myeonghyeon Jang julianminci1@gmail.com

ORCID Jiseon Heo 0009-0007-3747-1649 Myeonghyeon Jang 0009-0008-1530-9488

# 1. Introduction

In 2016, Korean wage earners aged 35–54 were less likely to hold an attained tertiary degree than those aged 20–29 (52.5% versus 59.6%). By 2026, the ranking had reversed: 71.0% of prime-age wage earners held an attained college or university degree, compared with 63.4% of young wage earners. This crossover reflects the rapid arrival into prime working ages of cohorts that reached college-entry age during South Korea's historic higher-education expansion, when the advancement rate of high-school graduates to higher education climbed from 33.2% in 1990 to 82.1% in 2005 (Choi, 2015), reshaping Korea's early-career labor market across college types (Lee, 2024) and its age-skill occupational structure over subsequent decades (Kim et al., 2025). As classic cohort-based labor-supply research demonstrates, shifts in relative educational attainment across adjacent birth cohorts can substantially alter age-group labor-market comparisons (Card & Lemieux, 2001). When researchers assess whether generative artificial intelligence (AI) is displacing young workers by tracking youth employment shares in AI-exposed occupations, a sharp question immediately arises: how much of an observed decline in the youth share reflects changes among young workers, and how much reflects rapid educational upgrading in the prime-age comparison group?

Since the release of ChatGPT in November 2022, an active literature has investigated whether generative AI acts as seniority-biased technological change. Using U.S. administrative payroll data, Brynjolfsson et al. (2025) report relative employment declines among workers aged 22–25 in automation-prone AI-exposed occupations driven by reduced hiring, and Hosseini and Lichtinger (2025) document slower junior hiring relative to senior hiring inside U.S. firms adopting generative AI. At the same time, household-survey studies emphasize that relative youth shares and employment levels can tell different stories: Stober (2026) documents declining youth shares in AI-exposed U.S. occupations without a statistically significant contraction in youth employment levels, Bhardwaj (2026) decomposes U.S. Current Population Survey relative youth declines to show that older-worker movements contribute substantially to the gap, and Tucker (2026) highlights rising youth educational attainment as a possible source of delayed labor-market entry, while Danish matched employer-employee data show minimal short-run aggregate effects of early LLM adoption (Humlum & Vestergaard, 2025).

The timing of these changes complicates causal attribution. Frank et al. (2026, Figure 2C–D) compare the first jobs of U.S. college graduates at the same point after graduation. Even before ChatGPT’s release, the 2021 and 2022 cohorts entered occupations in the top decile of exposure to large language models at lower rates than earlier cohorts. Our Korean surveys measure employment stocks. We therefore test whether youth employment shares were already diverging by occupational AI exposure before the release.

A parallel literature stresses that occupational AI exposure correlates strongly with teleworkability ($r \approx 0.75$–$0.85$): because coworker proximity supports junior workers' learning (Emanuel et al., 2026), controlling for remote-work feasibility sharply attenuates standalone AI gradients in early-career hiring across four English-speaking economies (Lambert & Schindler, 2026), where harmonized global surveys show remote work stabilized at roughly twice the frequency observed in Asia (Aksoy et al., 2022, 2025).

South Korea provides an illuminating setting to separate youth contraction from comparison-group upgrading. Because AI-exposed professional and clerical occupations have historically been tertiary-intensive ($r = 0.75$ with baseline college share), an expanding pool of college-educated prime-age workers can raise prime-age employment faster in AI-exposed occupations and mechanically push down the youth share, $Y/(Y + P)$, even if within-group occupational sorting probabilities do not change. Moreover, because formal remote-work utilization among Korean wage workers peaked at only 5.43% in 2021 and retreated to 2.29% by 2026, conditioning on teleworkability serves as a clean sensitivity benchmark rather than a reflection of mass hybrid work. We analyze 20 semiannual waves of Korea's Local Area Labor Force Survey (Type B, 2016H2–2026H1), spanning 8,014,424 individual records across 163 civilian three-digit occupations (KSCO-8) linked to Eloundou et al. (2024), International Labour Organization (Gmyrek et al., 2025), and Felten et al. (2023) AI exposure measures alongside Dingel and Neiman (2020) teleworkability.

Focusing on the recent (post-ChatGPT) comparison between 2021–2022 and 2023–2026H1, our analysis yields two core empirical findings. First, an exact symmetric two-factor Shapley decomposition of $Y/(Y + P)$ (Shorrocks, 2013) shows that expanding prime-age employment—not contracting youth employment—accounts for most of the recent youth-share decline (Table 2). Across 154 common positive occupations, a one-standard-deviation increase in baseline Eloundou AI exposure is associated with a −1.08 percentage point ($p < 0.001$) change in the youth share, comprising a −1.19 percentage point ($p < 0.001$) prime-age headcount contribution and a +0.11 percentage point ($p = 0.699$) youth headcount contribution (−1.38 versus +0.35 percentage points conditional on teleworkability). Across the three primary exposure measures (flat Eloundou, branch-average Eloundou, and ILO 2025), prime-age headcounts consistently make the larger estimated contribution in the recent window (−1.38, −1.12, and −0.82 percentage points jointly). Meanwhile, relative youth headcount declines are not precisely detected (baseline AI-only estimate: +0.42 log points, 95% CI [−3.46, +4.30]), leaving open modest negative adjustments or slower counterfactual growth.

Second, extending beyond U.S. age decompositions (Stober, 2026; Bhardwaj, 2026) to quantify the *comparison-group educational mechanism*, we hold 2018–2019 conditional occupational wage-employment probabilities constant across sex × five-year age × attained-education cells (Kitagawa, 1955) and apply realized national population counts (Table 3). Shifting sex and age composition *without* education predicts a negative prime-age log-employment gradient (−0.33 log points). Incorporating attained education reverses the sign to +5.66 log points, reproducing 71.4% of the observed baseline AI-only prime-age gradient (+7.93). This sign reversal is our central conceptual finding: demographic aging alone moves in the wrong direction, whereas educational upgrading in the prime-age workforce drives substantial relative prime-age growth in AI-exposed jobs. At the same time, the exact fraction reproduced is sensitive to conditioning on teleworkability and exposure index choice—falling from 71.4% to 38.1% under flat Eloundou and from 72.5% to 52.7% under branch-average Eloundou when teleworkability is added, and from 55.0% to 11.7% under ILO 2025 (with long-horizon 2024–2026H1 versus 2018–2019 comparisons documented alongside in Section 3.4 and Appendix Table A.12).

Four additional diagnostics clarify the boundaries of occupational exposure difference-in-differences (DiD) inference in cross-sectional survey data (Sections 4–5): 20-wave event studies consistently reject pre-2023 parallel trends across clustering levels while post-2023–2025 joint tests are cluster-sensitive and parametric level-and-slope break tests around 2023 do not detect breaks of the specified form; recent-tenure ($\leq 12$ months) point estimates shift noticeably when weights match baseline recent-tenure counts rather than total employment; separating currently enrolled college non-completers (four-category education coding) from completed-degree categories (three-category attained education) shifts AI coefficients significantly ($p < 0.001$); and occupation-level incumbent counts reveal opposing trajectories behind falling youth shares, exemplified by growing software professionals (KSCO 222) versus shrinking accounting and bookkeeping clerks (KSCO 331).

Domestically, these findings complement both Bank of Korea industry-level National Pension studies documenting youth declines and 50s gains in AI-exposed service sectors (Han & Oh, 2025; Oh & Oh, 2026) and National Assembly Budget Office occupational analyses finding limited evidence of a monotonic youth employment or hiring decline (Cheon, 2026; National Assembly Budget Office, 2026), by showing how prime-age educational upgrading moves occupational denominators in household survey data.

Section 2 describes Korea's educational reversal, remote-work context, microdata, and crosswalks. Section 3 presents the symmetric age-headcount decomposition, demographic-educational standardization, and cross-measure sensitivity. Section 4 evaluates identification boundaries across weighting, education coding, event studies, and parametric breaks. Section 5 contrasts key occupations and summarizes supplementary margins. Section 6 concludes.

# 2. Institutional Context, Data, and Measurement

## 2.1 Educational Reversal and Remote-Work Context in Korea

South Korea's prime-age workforce underwent an unusually rapid educational transformation between 2016 and 2026 as cohorts that reached college-entry age during the 1990–2005 higher-education expansion (when high-school graduates' advancement rate to higher education rose from 33.2% to 82.1%; Choi, 2015) progressed into ages 35–54. Panel A of Table 1 and Figure 1(a) track *attained* tertiary-degree shares (completed two-year college, four-year university, or graduate school) from the Local Area Labor Force Survey. Between 2016 and 2026, the attained tertiary share of prime-age wage workers (aged 35–54) climbed by 18.5 percentage points—from 52.46% to 70.97% (and from 38.72% to 53.22% for four-year university degrees or higher)—with prime-age women rising 25.1 percentage points (44.78% to 69.84%) and prime-age men rising 14.0 percentage points (57.82% to 71.85%). Across the *entire* prime-age population (employed and non-employed combined), attained tertiary shares jumped from 49.03% to 66.93%. Over the same decade, attained tertiary shares among young wage workers (aged 20–29) rose more modestly from 59.65% to 63.39%, so that prime-age wage workers overtook young wage workers around 2021. Furthermore, because South Korea's mandatory military service delays university completion and labor-market entry for young men, attained tertiary shares among young wage workers in 2026 remain 15.3 percentage points lower for men (55.4%) than for women (70.7%), and 16.3%–18.2% of young wage workers (31.3%–33.8% of the total youth population) are currently enrolled, on leave, or non-graduating college students—distinguishing attended program level from attained degree status (examined in Section 4.2).

Korea's remote-work environment provides a complementary institutional backdrop and explains why we treat teleworkability as a conditioning check. In harmonized international surveys, post-pandemic remote work stabilized at roughly twice as many days per week in English-speaking economies as in Asia (Aksoy et al., 2022, 2025). To track within-Korea trends across a full decade, Panel B of Table 1 and Figure 1(b) report the weighted share of Korean wage workers utilizing formal remote or telework arrangements under flexible-work programs in ten annual waves of the Economically Active Population Survey (EAPS) August Supplement (2017–2026), harmonized strictly to the 11th Korean Standard Industrial Classification (KSIC-11) and 8th Korean Standard Occupational Classification (KSCO-8). Formal remote-work utilization stood at 0.29% in 2017 and 0.46% in 2019, peaked at 5.43% in August 2021 (1,095 unweighted users among 25,367 wage workers), and retreated to 2.29% by August 2026. Only Information and Communications (Section J) sustained double-digit utilization in 2026 (24.85% in 2021 to 14.57% in 2026), while Finance and Insurance (Section K: 14.28% to 4.86%), Professional, Scientific, and Technical Activities (Section M: 14.11% to 7.38%), and Public Administration (Section O: 10.70% to 1.54%) declined sharply. Independent benchmarks from the 6th (2020) and 7th (2023) Korean Working Conditions Surveys (KWCS) confirm low home-based work: wage workers working from home "sometimes" or more frequently comprised 2.50% in 2020 and 3.75% in 2023 ("almost all of the time" or "always": 1.01% and 1.42%). Because EAPS measures formal program utilization rather than firm attendance policies, we characterize this pattern strictly as a post-2021 retreat in formal remote-work use.

**Figure 1. Institutional backdrop in South Korea: cohort educational reversal (2016–2026) and formal remote-work utilization (2017–2026).**

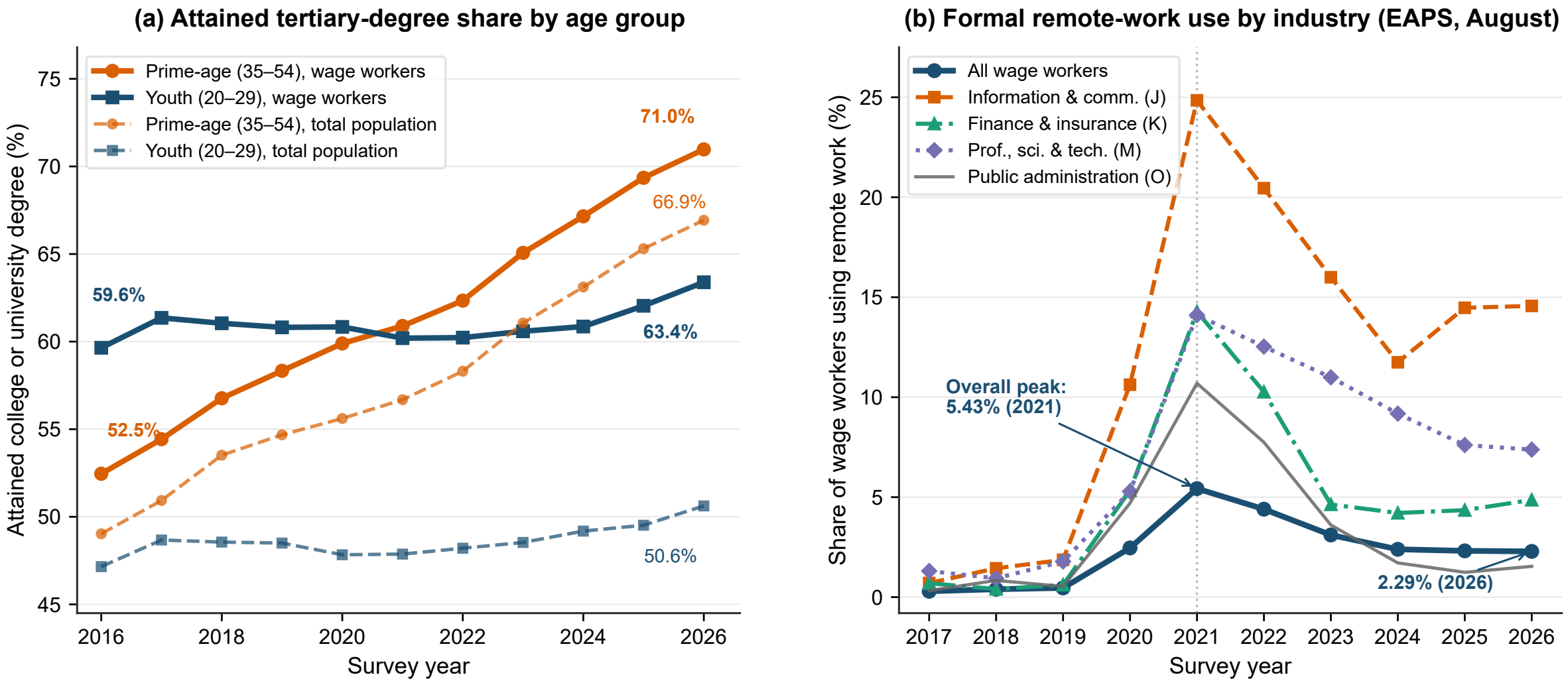

*Notes:* Panel (a) plots the weighted share holding an attained college or university degree (completed two-year college, four-year university, or graduate school) for prime-age (aged 35–54) and young (aged 20–29) wage workers and total population across 20 semiannual waves of the Local Area Labor Force Survey (2016H2–2026H1; 2016 denotes 2016H2, 2026 denotes 2026H1, and 2017–2025 are two-wave calendar-year averages). Panel (b) plots the weighted share of wage workers utilizing formal remote or telework arrangements under flexible-work programs from the Economically Active Population Survey (EAPS) August Supplement (2017–2026), harmonized strictly to KSIC-11 across all years, for all wage workers and four knowledge-intensive sectors: Information and Communications (J), Finance and Insurance (K), Professional, Scientific, and Technical Activities (M), and Public Administration (O).

## 2.2 Primary Microdata and Outcome Definitions

Our primary microdata consist of 20 consecutive semiannual waves (April and October, 2016H2–2026H1) of the Local Area Labor Force Survey (Type B: national three-digit occupation release), compiled by the Ministry of Data and Statistics, Republic of Korea (formerly Statistics Korea) and accessed via the Microdata Integrated Service (MDIS). The pooled dataset contains 8,014,424 individual records (377,352 to 435,770 respondents per wave) with zero invalid education codes outside the official 0–7 classification. Appendix Table A.6 audits all 20 waves across the 2022H2 sample redesign, and Section 4.3 verifies robustness to excluding 2022H2.

Following recent comparisons of early-career versus prime-age workers (Brynjolfsson et al., 2025; Bhardwaj, 2026), we define youth ($Y$) as civilian wage workers aged 20–29 and prime-age workers ($P$) as civilian wage workers aged 35–54 across all 163 civilian three-digit KSCO-8 occupations, excluding military personnel (major group A) and unpaid or self-employed workers. Omitting workers aged 30–34 provides a clean five-year buffer between early-career entrants and established prime-age cohorts, preventing late-twenties workers—including Korean men entering the labor market after mandatory military service—from crossing directly into the comparison group over our decade-long sample. Our primary occupation-wave outcome is the youth employment share,

$$s_{ot} = 100 \times Y_{ot} / (Y_{ot} + P_{ot}) \tag{1}$$

analyzed alongside log incumbent headcounts, $100 \times \ln(\mathrm{Y}_{\mathrm{ot}})$ and $100 \times \ln(\mathrm{P}_{\mathrm{ot}})$, and the log ratio $100 \times \ln(\mathrm{Y}_{\mathrm{ot}}/\mathrm{P}_{\mathrm{ot}})$. We also construct a recent-tenure incumbent subsample of wage workers with job tenure $\leq 12$ months at the survey date. Because cross-sectional short tenure includes experienced job switchers and omits hires who separated before the survey week, we refer to this group strictly as *recent-tenure incumbent employees* rather than *new hires*. All microdata files code biological sex as a binary indicator (male/female), used directly in the sex-by-age Shapley decompositions in Section 3.3.

## 2.3 Occupational Exposure Indices and Crosswalks

We link the 163 civilian KSCO-8 occupations to international exposure indices using official crosswalks (KSCO-8 to KSCO-7, KSCO-8 to ISCO-08, and ISCO-08 to U.S. O*NET-SOC 2010/2019):

1. **Baseline generative AI exposure:** Eloundou et al. (2024) human-rated beta score (flat crosswalk), measuring the share of occupational tasks whose completion time can be reduced by at least half using LLMs and LLM-powered software.

2. **Alternative AI exposure indices and crosswalks:** (i) hierarchical branch-equal averaging of the Eloundou AI and Dingel–Neiman teleworkability scores, which averages SOC codes within each ISCO-08 unit before averaging across ISCO-08 codes within each KSCO-8 occupation; (ii) the ILO 2025 refined global generative AI exposure index (Gmyrek et al., 2025, refining Gmyrek et al., 2023, linked natively at ISCO-08 across 159 matched occupations); and (iii) Felten et al. (2023) Language Modeling exposure (extending Felten et al., 2021, across 163 occupations).

3. **Teleworkability and Korean remote-work benchmarks:** Dingel and Neiman (2020) O*NET teleworkability (flat, branch-average, and BLS-weighted variants), indirect occupation-level Korean EAPS remote-work proxies combining 2021–2022 (and 2024–2025) EAPS industry × major-occupation utilization rates with baseline occupation industry shares, and KWCS 7th-wave occupation-level home-work shares ("sometimes" or more, with 25 sparse cells of 1–10 observations and 3 unmatched occupations flagged in Appendix Table A.1).

Every exposure index is standardized across the 163 occupations using fixed 2018–2019 baseline total employment weights to mean zero and standard deviation one. Across the common complete-case sample of 156 occupations in Appendix Table A.2, baseline Eloundou AI exposure correlates at $r = 0.820$ with Dingel–Neiman teleworkability ($r = 0.739$ under branch averaging), $r = 0.875$ with ILO 2025, $r = 0.908$ with Felten LM, and $r = 0.749$ with baseline 2018–2019 attained tertiary intensity, whereas ILO 2025 exhibits a noticeably lower correlation with baseline tertiary intensity ($r = 0.604$).

# 3. Main Mechanisms: Age-Headcount Decomposition and Demographic-Educational Standardization

## 3.1 Comparison Windows, Observation Units, and Weighting

Our primary comparison is the recent (post-ChatGPT) window (2023H1–2026H1 versus 2021H1–2022H2), complemented by a pre-pandemic long-horizon window (2024H1–2026H1 versus 2018H1–2019H2).

We use two transparent regression designs matched to each analysis. In Tables 2–4, the observation unit is the occupation × wave cell (o, t), weighted by fixed 2018–2019 total wage employment:

$$y_{ot} = \alpha_o + \gamma_t + \beta_{\mathrm{AI}} \, (Z_o^{\mathrm{AI}} \times \mathrm{Post}_t) + \beta_{\mathrm{DN}} \, (Z_o^{\mathrm{DN}} \times \mathrm{Post}_t) + \varepsilon_{ot} \tag{2}$$

with three-digit occupation fixed effects ($\alpha_o$), semiannual wave fixed effects ($\gamma_t$), and three-digit occupation-clustered standard errors. Across all 163 occupations in the recent window, this fixed-weight occupation-wave design yields an AI-only youth-share gradient of −1.06 percentage points (Table 4). In Panels A and B of Table 5 and in Table 6 (Section 4), where controls interact industry, education, sex, and wave, the observation unit is the occupation × industry × sex × education × wave cell (c, t), weighted by current-wave combined youth and prime-age headcounts (yielding −0.81 percentage points in the recent window under baseline occupation-and-wave fixed effects S0, or current recent-tenure headcounts for recent-tenure regressions). Panel C of Table 5 compares fixed versus current-wave weights on the identical 162-occupation recent-tenure sample.

## 3.2 Symmetric Age-Headcount Decomposition of Youth Share Changes

Using each occupation's pre-period mean incumbent headcounts ($\bar{Y}_{o0}$, $\bar{P}_{o0}$), we decompose the occupation-wave youth-share change exactly into youth-headcount and prime-age-headcount contributions via a symmetric two-factor Shapley decomposition (Shorrocks, 2013):

$$\begin{aligned}
& s(Y_{ot}, P_{ot}) - s(\bar{Y}_{o0}, \bar{P}_{o0}) \\
& \quad = \tfrac{1}{2} \, [(s(Y_{ot}, \bar{P}_{o0}) - s(\bar{Y}_{o0}, \bar{P}_{o0})) + (s(Y_{ot}, P_{ot}) - s(\bar{Y}_{o0}, P_{ot}))] \\
& \quad + \tfrac{1}{2} \, [(s(\bar{Y}_{o0}, P_{ot}) - s(\bar{Y}_{o0}, \bar{P}_{o0})) + (s(Y_{ot}, P_{ot}) - s(Y_{ot}, \bar{P}_{o0}))]
\end{aligned} \tag{3}$$

Because equation (3) is an exact identity in every cell, estimating equation (2) on $s_{ot}$, $\Delta s_{ot}^{Y}$, and $\Delta s_{ot}^{P}$ guarantees $\hat{\beta}_{obs} = \hat{\beta}^{Y} + \hat{\beta}^{P}$. Tables 2 and 3 use the identical common strictly positive sample (G = 154 occupations, N = 1,644 occupation-waves in the recent window; G = 155, N = 1,352 in the long-horizon window).

Table 2 and Figure 2(a) present the baseline Eloundou decomposition. In the recent window (Table 2, Panel A: 2023–2026H1 versus 2021–2022), the AI-only youth share fell by −1.08 percentage points per SD of AI exposure (SE = 0.23, $p < 0.001$). Decomposing this decline shows that youth headcount changes ($\Delta s^{Y}$) contributed +0.11 percentage points (SE = 0.28, $p = 0.699$, 95% CI [−0.45, +0.67]), whereas prime-age headcount growth ($\Delta s^{P}$) contributed −1.19 percentage points (SE = 0.20, $p < 0.001$, 95% CI [−1.59, −0.79]). Conditioning simultaneously on Dingel–Neiman teleworkability reinforces the contrast: out of a −1.03 percentage point ($p = 0.008$) conditional AI decline, youth headcounts contributed +0.35 percentage points ($p = 0.442$) while prime-age headcounts contributed −1.38 percentage points ($p < 0.001$, 95% CI [−2.16, −0.60]). The long-horizon window (Table 2, Panel B: 2024–2026H1 versus 2018–2019) displays the same baseline pattern: AI-only observed −2.11 percentage points ($p = 0.001$) splits into −0.14 ($p = 0.799$) from youth versus −1.97 ($p < 0.001$) from prime-age headcounts (joint AI: −2.35 = −0.18 youth − 2.16 prime-age). Across both comparison windows, conditional teleworkability coefficients are small and statistically insignificant ($p \geq 0.527$).

**Figure 2. Symmetric age-headcount decomposition of youth shares and demographic-education standardization of log employment (baseline Eloundou AI exposure).**

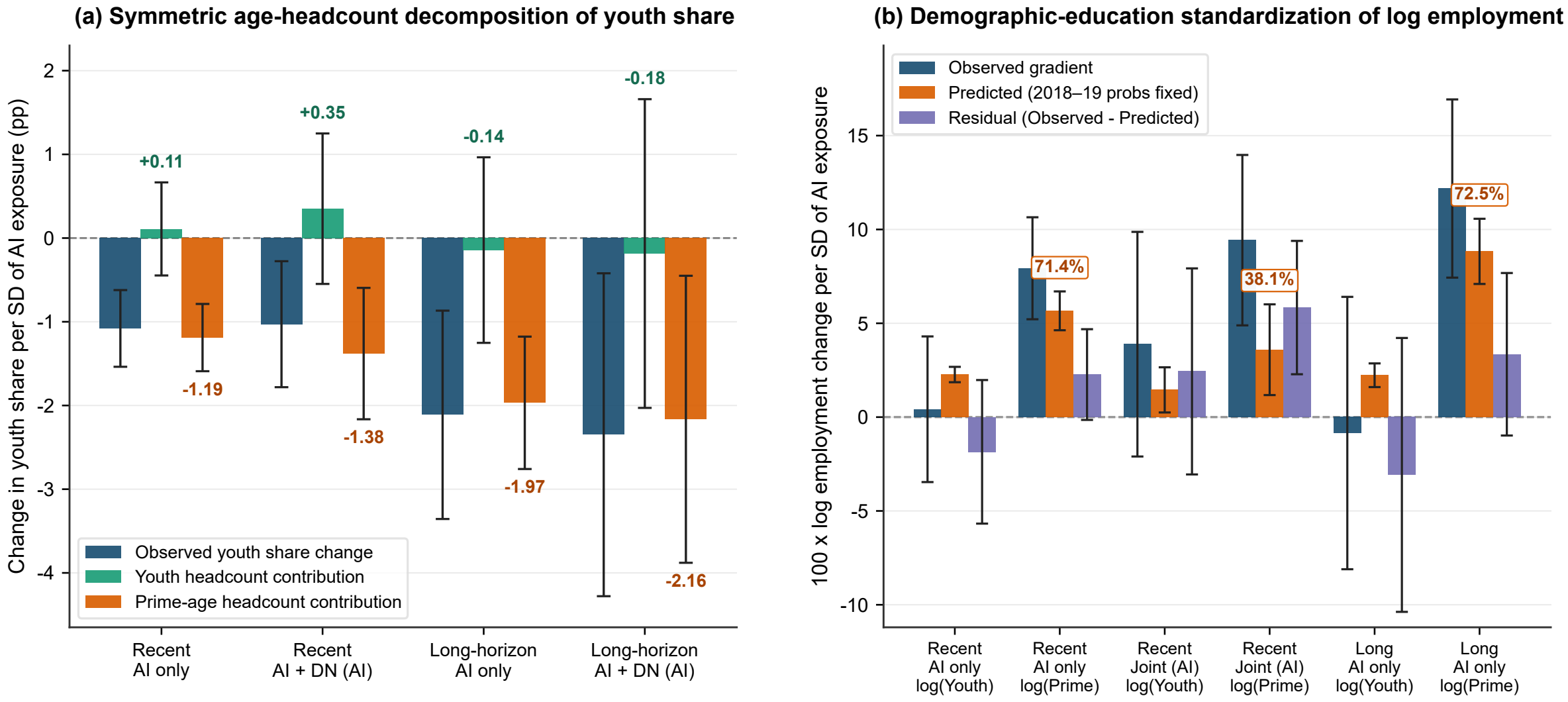

*Notes:* Estimates use the common strictly positive sample (G = 154 three-digit KSCO-8 occupations in the recent window: 2023–2026H1 versus 2021–2022; G = 155 in the long-horizon window: 2024–2026H1 versus 2018–2019), weighted by fixed 2018–2019 total employment with occupation-clustered 95% confidence intervals. Panel (a) decomposes the observed change in youth share $Y/(Y + P)$ per 1 SD of baseline Eloundou et al. (2024) AI exposure into exact symmetric youth-headcount ($\Delta s^Y$) and prime-age-headcount ($\Delta s^P$) contributions (Eq. 3) for AI-only and joint AI + Dingel–Neiman (DN) teleworkability specifications. Panel (b) compares observed log-employment gradients ($100 \times \Delta \ln Y$ and $100 \times \Delta \ln P$) against composition-predicted gradients (holding 2018–2019 sex × five-year age × attained-education conditional occupational wage-employment probabilities fixed; Eq. 4) and unexplained residuals (Observed − Predicted). Boxed percentages show the ratio of predicted to observed prime-age log-employment gradients; cross-index sensitivity across branch-average Eloundou and ILO 2025 measures appears in Appendix Table A.12.

### 3.3 Demographic and Attained-Education Standardization of Log Employment and Shares

To test how much of the prime-age expansion is reproduced mechanically by realized changes in Korea's demographic and educational distribution, we construct a Kitagawa (1955) fixed-probability standardization. Let $\pi_{o|c}^0$ denote the pooled 2018–2019 baseline probability that an individual in national population cell c = (sex × 5-year age group × attained education) works as a wage earner in occupation o, and let $N_{ct}$ denote the actual national population (employed plus non-employed) in cell c at wave t. Holding $\pi_{o|c}^{0}$ fixed yields composition-predicted occupation-wave headcounts:

$$\hat{Y}_{ot} = \sum\nolimits_{c \in Y} \pi_{o|c}^{0} N_{ct}, \qquad \hat{P}_{ot} = \sum\nolimits_{c \in P} \pi_{o|c}^{0} N_{ct} \tag{4}$$

where Y and P index cells aged 20–29 and 35–54, respectively. Equation (4) holds baseline conditional occupational wage-employment probabilities strictly fixed and varies only realized national population counts by sex, age, and attained education; it does not isolate causal demand shocks or separately identify cohort replacement from within-cohort credential shifts, though cohorts reaching college-entry age during Korea's 1990–2005 expansion (Choi, 2015) provide a well-documented cohort source of the observed 35–54 educational shift. We estimate equation (2) on observed outcomes $y_{ot}$, predicted outcomes $\hat{y}_{ot}$, and residuals $r_{ot} = y_{ot} - \hat{y}_{ot}$ across $y \in \{100 \ln P, 100 \ln Y, 100 \ln(Y/P), s\}$, and repeat equation (4) omitting education (sex × five-year age only).

Table 3 and Figure 2(b) report the baseline Eloundou standardization on the common positive sample:

1. **Sign reversal when attained education is added (Table 3, Panel E versus Panel A):** Shifting sex and five-year age counts *without* education predicts a negative prime-age log-employment gradient in AI-exposed occupations: −0.33 log points ($p < 0.001$) in the recent window and −1.13 log points ($p < 0.001$) in the long-horizon window. Adding attained education reverses the sign to +5.66 log points ($p < 0.001$) in the recent window and +8.83 log points ($p < 0.001$) in the long-horizon window.

2. **Baseline AI-only prime-age reproduction:** Against observed prime-age log-employment gradients of +7.93 ($p < 0.001$) in the recent window (Panel A) and +12.18 ($p < 0.001$) in the long-horizon window (Panel C), demographic-educational composition reproduces 71.4% (conditional Fieller 95% CI [54.3%, 102.8%]) and 72.5% ([52.9%, 112.7%]), leaving statistically insignificant residuals (+2.27, $p = 0.066$; +3.35, $p = 0.129$).

3. **Conditioning jointly on teleworkability:** Including Dingel–Neiman teleworkability raises the observed conditional AI prime-age gradient to +9.43 ($p < 0.001$) in the recent window (Panel B) and +14.88 ($p < 0.001$) in the long-horizon window (Panel D), while lowering the predicted AI component to +3.59 ($p = 0.004$) in the recent window and +5.23 ($p = 0.012$) in the long-horizon window. The reproduced ratio moderates to 38.1% (conditional Fieller 95% CI [16.6%, 62.4%]) in the recent window and 35.1% ([10.6%, 69.0%]) in the long-horizon window, with statistically significant prime-age residuals remaining (+5.84, $p = 0.001$; +9.65, $p = 0.009$).

4. **Youth log employment (100 × ln Y):** Observed youth log-employment gradients are statistically indistinguishable from zero: +0.42 log points (SE = 1.96, $p = 0.831$, 95% CI [−3.46, +4.30]) in the recent AI-only model and −0.85 (SE = 3.67, $p = 0.818$, 95% CI [−8.11, +6.41]) in the long-horizon AI-only model (joint AI: +3.89 and +3.24, both $p \geq 0.201$), with imprecise negative residuals (−1.85, $p = 0.341$; −3.08, $p = 0.406$). Relative youth headcount declines are therefore not precisely detected, while wide confidence intervals encompass modest negative changes and cross-sectional incumbent stocks do not measure hiring flows or counterfactual youth growth. (Supplementary $\ln(1 + x)$ checks across all 163 occupations appear in Appendix Table A.7, treated strictly as auxiliary given scale dependence at zero; Chen & Roth, 2024.)

Table 4 extends the youth-share standardization across all 163 occupations ($N = 1,791$ in the recent window; $N = 1,465$ in the long-horizon window), adding conditional Fieller (1954) 95% confidence intervals (conditional on fixed 2018–2019 probabilities) and exact four-group Shapley sex-by-age decompositions. Demographic-educational shifts reproduce 54.4% of the recent-window AI-only youth-share decline (Fieller 95% CI [37.2%, 92.3%]; long-horizon 50.0%, [31.0%, 116.3%]) and 36.6% ([8.8%, 123.1%]) jointly (long-horizon 25.4%, [1.0%, 112.0%]), whereas omitting education predicts a positive share shift (+0.10 pp in the recent window; +0.37 pp in the long-horizon window). Figure 3(a) plots the 20-wave series with the four 2018–2019 waves normalized to zero by construction: despite mild seasonal fluctuations (such as −0.34 pp in 2020H2 to −0.16 pp in 2021H1), the education-inclusive predicted curve follows a steady secular downward trend while the sex-and-age-only curve drifts upward. In Panel B of Table 4, exact Shapley averaging across all $4! = 24$ permutations of the four binary sex-by-age groups shows that both prime-age men (−0.488 pp in the recent window; −0.742 pp in the long-horizon window) and prime-age women (−0.444 pp; −0.813 pp) drive the AI-only educational shift while youth cohorts partially offset it (+0.182 pp young men; +0.076 pp young women in the recent window); conditioning on teleworkability concentrates the remaining conditional AI educational shift among prime-age men (−0.460 pp versus −0.096 pp for prime-age women). Appendix Table A.8 confirms stability across alternative baseline sorting years (2017–2018, 2018–2019, and 2019: 54.2%–54.6% AI-only, 36.6%–36.9% joint under fixed 2018–2019 total-employment weights).

### 3.4 Sensitivity of Core Decompositions to Crosswalks and Alternative AI Indices

To test whether Tables 2 and 3 depend on crosswalk construction or index choice, Appendix Table A.12 re-estimates both tables directly from the raw microdata across four index/crosswalk combinations in both windows and models (16 specifications): (i) baseline flat Eloundou + DN ($G = 154/155$), (ii) hierarchical branch-average Eloundou + branch-average DN ($G = 154/155$), (iii) native ISCO-08 ILO 2025 + DN ($G = 150/151$), and (iv) flat Eloundou + DN restricted to the exact ILO occupation support ($G = 150/151$).

Two clear boundaries emerge from Appendix Table A.12:

- **Recent-window prime-age contribution across measures:** In the recent window (Table A.12, Panel A: 2023–2026H1 versus 2021–2022), the prime-age headcount contribution ($\Delta s^P$) is negative and individually statistically significant in all eight AI-only and joint AI + DN specifications. Across the three primary exposure measures under joint AI + DN, $\Delta s^P$ equals −1.38 pp ($p < 0.001$) for flat Eloundou, −1.12 pp ($p = 0.002$) for branch-average Eloundou, and −0.82 pp ($p = 0.011$, versus youth −0.19 pp, $p = 0.640$) for ILO 2025 (and −1.48 pp, $p < 0.001$, when flat Eloundou is restricted to the 150-occupation ILO support). Note that under joint ILO + DN, while $\Delta s^P$ is individually significant, the difference between the prime-age and youth contributions is not statistically distinguishable. In the long-horizon window (Table A.12, Panel B: 2024–2026H1 versus 2018–2019), prime-age growth likewise dominates across all Eloundou specifications and AI-only ILO (−1.59 versus −0.49 pp), whereas under joint ILO + DN in the long-horizon window the share decline (−1.76 pp) splits almost evenly in point estimates between youth (−0.84 pp, $p = 0.276$) and prime-age (−0.92 pp, $p = 0.169$).

- **Index sensitivity of the reproduced prime-age ratio:** In AI-only regressions, demographic-educational composition reproduces a large share of prime-age log-employment growth across all measures in the recent window: 71.4% (flat Eloundou), 72.5% (branch-average Eloundou), 55.0% (ILO 2025, conditional Fieller 95% CI [41.0%, 75.5%]), and 69.6% (flat Eloundou on ILO support), with comparable long-horizon figures (72.5%, 74.8%, 57.1%, and 69.6%). Adding teleworkability reduces the reproduced share under every measure: from 71.4% to 38.1% for flat Eloundou, from 72.5% to 52.7% (95% CI [32.1%, 93.4%]; 58.2% long-horizon) for branch-average Eloundou, and from 55.0% to 11.7% (95% CI [−25.1%, 33.1%]; predicted +0.86, $p = 0.399$ against observed +7.33; 6.0% long-horizon) for ILO 2025. Comparing flat Eloundou (36.9%) against ILO 2025 (11.7%) on the identical 150-occupation sample shows that sample exclusions alone do not explain the lower conditional ratio under ILO 2025, which instead aligns with ILO 2025's weaker correlation with baseline tertiary intensity ($r = 0.604$ versus 0.749).

# 4. Identification Boundaries: Weighting, Education Coding, Pre-Trends, and Structural Breaks

## 4.1 Recent-Tenure Weighting Sensitivity

Panel C of Table 5 and Figure 3(b) compare three weighting schemes for recent-window recent-tenure ($\leq 12$ months) youth-share regressions on the identical 162 occupations ($N = 1{,}734$; long-horizon results in Appendix Table A.4). Under fixed 2018–2019 total-employment weights, the joint point estimates lean toward AI (−1.53, $p = 0.026$) relative to teleworkability (−0.00, $p = 0.996$), though equality is not rejected ($p = 0.242$). Matching weights to fixed 2018–2019 recent-tenure counts brings both point estimates together—AI −0.70 ($p = 0.260$) versus teleworkability −0.82 ($p = 0.185$; equality $p = 0.924$)—closely matching current-wave recent-tenure weights (−0.68 versus −0.70, $p = 0.989$).

## 4.2 Sensitivity to Education Controls, Coding Definitions, and Crosswalks

Panels A and B of Table 5 evaluate recent-window cell-level youth-share regressions (long-horizon results in Appendix Table A.3) across saturated S5 controls (occupation fixed effects plus industry × education × sex × wave fixed effects), four education codings (three-category attained degree, four-category education separating currently enrolled or non-graduating college students, highest attended program level, and completed graduates only), and alternative exposure mappings. Adding S5 controls moves the stock AI-only gradient from −0.81 pp (S0) to −0.47 pp under three-category attained education ($p = 0.012$), −0.18 pp under four-category education ($p = 0.314$), and −0.11 pp under highest attended program level ($p = 0.538$). In joint S5 models using baseline Eloundou exposure, AI coefficients are statistically insignificant across all four education codings (−0.28 to +0.09 pp, all $p \geq 0.349$), and AI-versus-DN equality is never rejected ($p = 0.600$–$0.957$).

In Panel B of Table 5, stacked occupation-clustered Wald tests ($G = 163$) show that separating college non-completers (four-category coding) from completed-degree categories (three-category attained education) shifts recent-window AI coefficients toward zero by +0.291 pp ($p < 0.001$, stock AI-only), +0.314 pp ($p < 0.001$, stock joint), +0.392 pp ($p < 0.001$, recent-tenure AI-only), and +0.448 pp ($p < 0.001$, recent-tenure joint), while leaving teleworkability virtually unchanged ($p = 0.584$–$0.620$). This formal test documents sharp coding sensitivity without assuming which classification is unbiased. Under branch-average crosswalks, the conditional S5 stock AI point estimate moves toward zero (−0.28 to −0.07 pp, $p = 0.787$), while native ILO 2025 yields −0.56 pp ($p = 0.036$; AI = DN $p = 0.387$) for stock and −0.17 pp ($p = 0.760$) for recent tenure.

**Figure 3. Twenty-wave composition counterfactual trajectories and weighting sensitivity in recent-tenure regressions.**

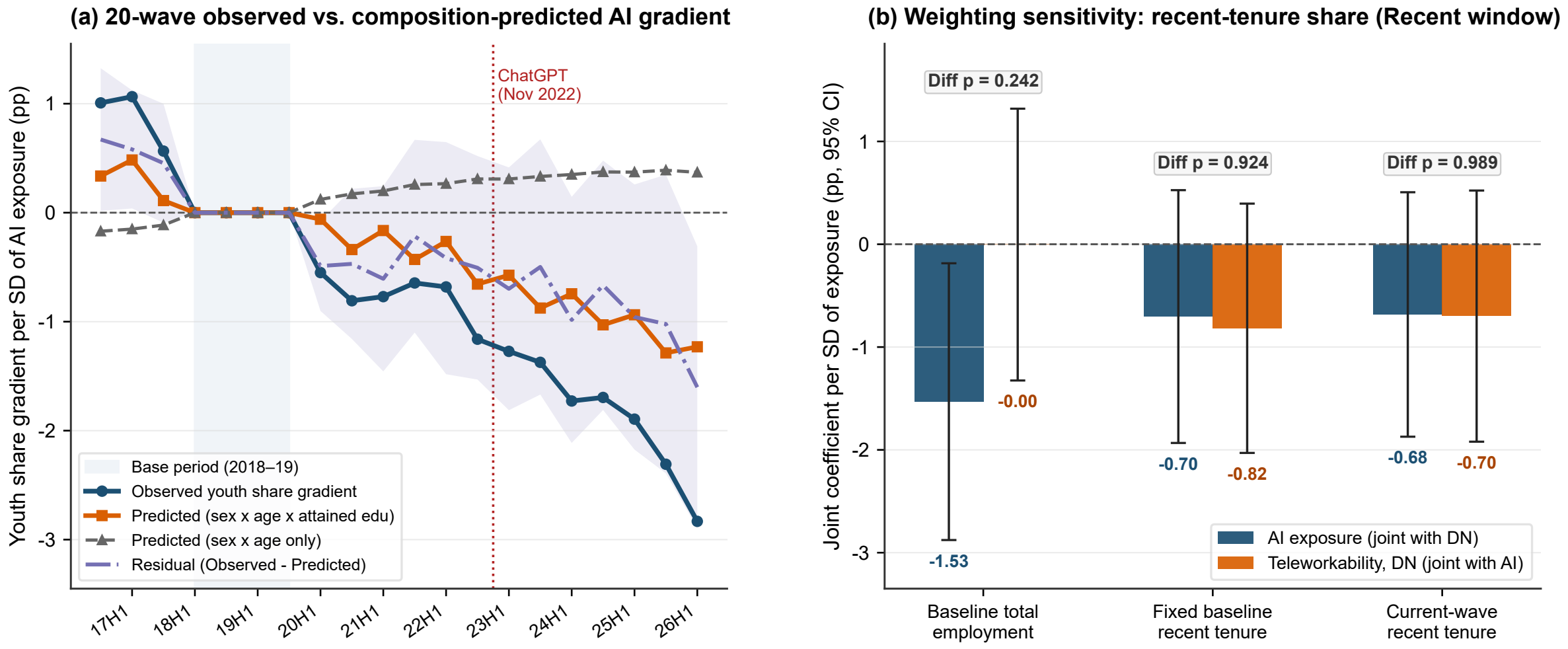

*Notes:* Panel (a) plots semiannual AI-only gradients (per 1 SD of baseline Eloundou AI exposure across all 163 occupations, with the four 2018–2019 baseline waves normalized to zero by construction) for observed youth shares, composition-predicted youth shares using sex × five-year age × attained education, composition-predicted youth shares using sex × five-year age only (omitting education), and unexplained residuals with occupation-clustered 95% confidence bands. Panel (b) compares joint AI exposure and Dingel–Neiman (DN) teleworkability coefficients in recent-window (2023–2026H1 versus 2021–2022) youth-share regressions for recent-tenure incumbents (≤ 12 months, G = 162 occupations) under baseline total employment, fixed baseline recent-tenure, and current-wave recent-tenure weights, reporting two-sided Wald *p*-values for $\beta_{\mathrm{AI}} = \beta_{\mathrm{DN}}$.

## 4.3 Event-Study Pre-Trends, Clustering Sensitivity, and Parametric Structural Breaks

Causal attribution of post-2022 gradients requires parallel pre-trends (Roth, 2022; Rambachan & Roth, 2023). On the cell-level S5 dataset (c indexing occupation × industry × sex × attained-education cells, weighted by current-wave headcounts), we estimate unconstrained 20-wave joint event studies (2016H2–2026H1):

$$
\begin{aligned}
s_{ct} = \alpha_{o(c)} &+ \gamma_{\mathrm{ind}(c),e(c),g(c),t} + \sum_{\tau \neq t_0} \beta_{\tau}^{\mathrm{AI}} \, (Z_{o(c)}^{\mathrm{AI}} \cdot 1[t = \tau]) \\
&+ \sum_{\tau \neq t_0} \beta_{\tau}^{\mathrm{DN}} \, (Z_{o(c)}^{\mathrm{DN}} \cdot 1[t = \tau]) + \varepsilon_{ct}
\end{aligned}
\tag{5}
$$

evaluating exact linear contrasts $\mathrm{R}\hat{\beta}$ across three base conventions: single 2022H2, true four-wave 2021–2022 average, and dropping the 2022H2 redesign wave (reference base 2022H1).

Figure 4 and Panel A of Table 6 show consistent rejections of pre-2023 parallel trends under both three-digit clustering (G = 163: stock $p \leq 0.001$; recent tenure $p = 0.001$–$0.014$) and two-digit clustering (G = 56, Appendix Table A.5: all $p \leq 0.004$). By contrast, post-2023–2025 joint Wald tests are cluster-sensitive: for stock employment, post-period joint tests do not reject under three-digit clustering ($p = 0.186$–$0.246$) but reject at the 5% level under two-digit clustering ($p =$ 0.032–0.043); recent-tenure post-period joint tests shift from $p$ = 0.047–0.080 (G = 163) to $p$ = 0.027–0.036 (G = 56).

Panel B of Table 6 tests the distinct null hypothesis of a parametric level jump or linear slope kink at 2023H1 above pre-existing linear exposure trends:

$$
\begin{aligned}
s_{ct} = \alpha_{o(c)} + \gamma_{\text{ind}(c),e(c),g(c),t} + \sum\nolimits_{k \in \{\text{AI, DN}\}} [\theta_1^k (Z_{o(c)}^k \cdot \tau_t) \\
+ \theta_2^k (Z_{o(c)}^k \cdot 1[t \geq 2023\text{H}1]) + \theta_3^k (Z_{o(c)}^k \cdot \tau_t \cdot 1[t \geq 2023\text{H}1])] + \varepsilon_{ct}
\end{aligned}
\tag{6}
$$

where $\tau_t$ denotes years relative to 2022H2. Across both stock and recent-tenure models (S0 and S5), Table 6 Panel B reports all four break parameters ($\theta_2^{AI}$, $\theta_2^{DN}$, $\theta_3^{AI}$, $\theta_3^{DN}$) alongside joint Wald tests of AI break terms ($\theta_2^{AI} = \theta_3^{AI} = 0$) and all four break terms ($\theta_2^{AI} = \theta_3^{AI} = \theta_2^{DN} = \theta_3^{DN} = 0$), none of which reject ($p$ = 0.105–0.749). The data therefore do not detect a structural break of the specified parametric form above pre-existing linear trends.

**Figure 4. Twenty-wave joint event-study estimates for AI exposure and teleworkability (2016H2–2026H1).**

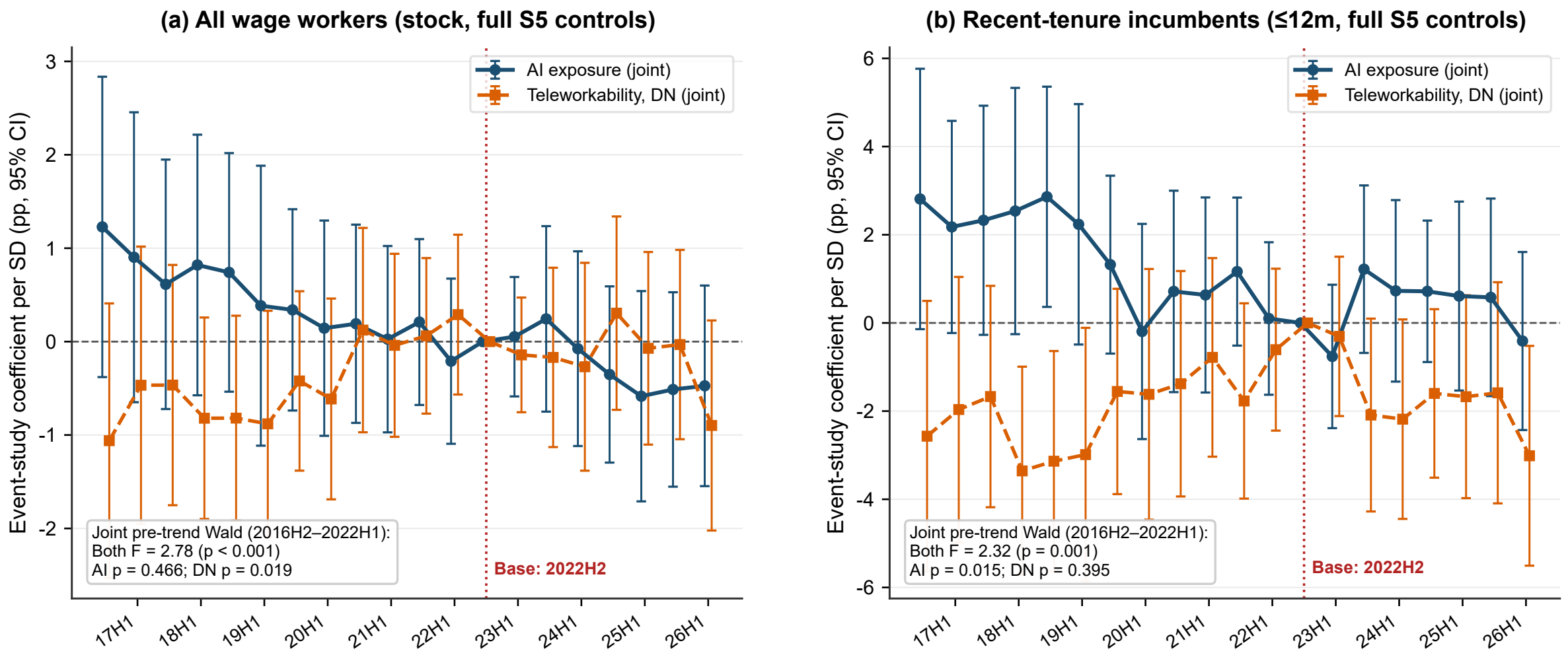

*Notes:* Each panel displays semiannual event-study coefficients and three-digit occupation-clustered 95% confidence intervals from Eq. (5) estimated jointly on cell-level data for standardized baseline Eloundou AI exposure and Dingel–Neiman (DN) teleworkability relative to 2022H2 across all 163 occupations under the saturated S5 specification (occupation FE plus industry × attained-education × sex × wave FE, weighted by current-wave headcounts). Panel (a) covers all wage workers (stock, N = 83,719 cells); Panel (b) covers recent-tenure incumbents (≤ 12 months, N = 51,689 cells). Inset boxes report three-digit cluster-robust joint Wald $F$-tests and $p$-values for all pre-2023 leads (2016H2–2022H1); two-digit clustering (G = 56) tests appear in Appendix Table A.5.

# 5. Occupation-Level Contrasts and Supplementary Margins

## 5.1 Divergent Incumbent Trajectories: Software Professionals Versus Accounting Clerks

Aggregate youth shares combine occupations expanding in youth headcounts with occupations experiencing genuine contraction. Table 7 reports youth shares alongside semiannual average incumbent wage-worker counts across nine high-AI occupations comparing 2021–2022 with 2024–2026H1, contrasting all-education totals with attained four-year university graduates (4yr+).

One contrast illustrates the mechanism directly. In Computer Systems and Software Professionals (KSCO 222; baseline Eloundou AI score = 0.58, Dingel–Neiman teleworkability = 1.00), four-year graduate youth incumbent headcounts rose by 20.5% (62.9k to 75.7k; 91.4k to 98.5k all education), yet the four-year youth share *fell* from 28.5% to 27.1% (32.9% to 29.2% all education) because prime-age four-year graduate incumbent headcounts grew even faster—by 29.7% (157.4k to 204.1k; 186.2k to 239.2k all education). By contrast, in Accounting and Bookkeeping Clerks (KSCO 331; ILO 2025 AI score = 0.58), youth incumbent headcounts fell sharply (139.2k to 107.5k all education; 62.0k to 53.5k four-year) while prime-age incumbent headcounts edged upward (445.8k to 459.3k all education; 172.9k to 203.2k four-year), lowering the youth share from 23.8% to 19.0% (26.4% to 20.8% four-year). The remaining seven occupations in Table 7 span both patterns, confirming that youth shares alone cannot separate rapidly expanding technical jobs from contracting clerical jobs.

### 5.2 Supplementary Margins in Appendix A

Three additional checks appear in Appendix A (Tables A.9–A.11). Within occupation × attained-education cells, four-year graduate relative log employment ($100 \times \ln(Y/P)$) in the recent window is near zero (+0.09, 95% CI [−3.19, +3.38] AI-only; +0.18, [−4.94, +5.30] joint; Table A.9). Year-over-year April-wave audits show that the terminal 2026H1 stock-share dip loads onto teleworkability rather than AI in joint models (−0.82 pp DN versus +0.09 pp AI under Eloundou), while recent-tenure attribution diverges across indices and follows earlier opposite-sign swings (Table A.10). Finally, across 12 college major fields for graduates aged 22–29 versus 35–54 (2019H1–2026H1), none of the outside-margin DiD gradients for employment, regular jobs, unemployment, or "resting" (쉬었음, one reported reason for labor-force inactivity) reach 5% significance, though ICT graduates descriptively experienced a −5.41 pp change in the youth-minus-prime regular-job gap alongside a +2.33 pp rise in the youth resting rate (+1.81 pp in the youth-minus-prime resting gap; Table A.11).

## 6. Conclusion

Diagnosing whether generative AI is closing early-career pathways requires separating three pieces of information that youth employment shares combine into a single ratio: how youth employment itself moved, how prime-age employment moved, and how the educational profile of the prime-age comparison group evolved. In South Korea, where prime-age wage earners overtook young wage earners in attained tertiary education between 2016 and 2026 (from 52.5% versus 59.6% to 71.0% versus 63.4%), failing to separate these components risks attributing comparison-group upgrading to youth displacement.

Our empirical decomposition establishes two central takeaways. First, in the recent post-ChatGPT window (2023–2026H1 versus 2021–2022), expanding prime-age incumbent employment—rather than contracting youth headcounts—made the larger estimated contribution to declining youth shares in AI-exposed occupations across our baseline and alternative exposure measures (prime-age joint contributions of −1.38, −1.12, and −0.82 percentage points), whereas relative youth headcount declines were not precisely detected. Second, holding 2018–2019 conditional occupational wage-employment probabilities fixed, sex and age changes alone predict a negative prime-age gradient in AI-exposed jobs, whereas adding attained education reverses its sign and reproduces a substantial—though measure- and specification-sensitive—fraction of the observed prime-age expansion. Together with pre-2023 parallel-trend rejections and sensitivity to weighting, clustering, and education coding, these results show why aggregate occupational youth-share regressions cannot be read directly as causal evidence of generative AI displacement.

These findings point to concrete research priorities across Asia and beyond. In other economies where rapid higher-education expansion has reshaped the educational attainment of established cohorts—such as Taiwan, Singapore, and China—evaluating AI's early-career labor impact warrants directly testing how comparison-group educational shifts interact with occupational exposure. Equally important, because cross-sectional household surveys track incumbent stocks rather than firm-level AI adoption, job postings, or hiring flows, combining employer technology surveys with linked administrative hiring records and post-2026H1 data remains essential for identifying causal labor-demand effects as generative AI diffusion matures.

---

**Data and replication.** The primary individual-level microdata from the Ministry of Data and Statistics, Republic of Korea (formerly Statistics Korea)—specifically the *Local Area Labor Force Survey* (Type B, 2016H2–2026H1) and the *Economically Active Population Survey August Supplement* (2017–2026)—were obtained via the Microdata Integrated Service (MDIS, https://mdis.kostat.go.kr/), and the *Korean Working Conditions Survey* (6th and 7th waves) was obtained from the Occupational Safety and Health Research Institute (OSHRI), Korea Occupational Safety and Health Agency. Institutional licensing terms prohibit third-party redistribution of raw microdata. The corresponding author can provide the public occupational exposure indices, crosswalks, variable documentation, input file checksums, aggregate tables and Python replication scripts upon reasonable request. Reproduction requires access to the licensed microdata.

**Author contributions.** **Jiseon Heo** contributed to the methodology, formal analysis, validation, visualization, and review and editing of the manuscript. **Myeonghyeon Jang** contributed to conceptualization, data curation, investigation and project administration and wrote the original draft.

**Acknowledgements.** We thank participants and reviewers who provided helpful methodological comments on earlier analytical drafts and verification packages. All remaining errors are our own.

**Funding and competing interests.** The authors received no specific grant for this research and declare no competing interests.

**Use of AI tools.** The authors used Google Gemini and OpenAI Codex to assist with drafting and checking Python code for data processing, econometric analysis and figures, organizing literature comparisons, and editing English prose. OpenAI Codex also assisted with reference checking and the preparation of this preprint. No individual microdata or restricted records were transmitted to external AI services. The authors conducted all raw data processing and estimation locally and take responsibility for the analysis and text.

# References

Aksoy, C. G., Barrero, J. M., Bloom, N., Davis, S. J., Dolls, M., & Zárate, P. (2022). Working from home around the world. *Brookings Papers on Economic Activity*, Fall 2022, 281–360. https://doi.org/10.1353/eca.2022.a901274

Aksoy, C. G., Barrero, J. M., Bloom, N., Davis, S. J., Dolls, M., & Zárate, P. (2025). The global persistence of work from home. *Proceedings of the National Academy of Sciences*, 122(27), Article e2509892122. https://doi.org/10.1073/pnas.2509892122

Bhardwaj, M. (2026). Young workers and generative-AI-exposed occupations: Evidence from the Current Population Survey, 2015–2026 [Preprint]. *arXiv*. https://arxiv.org/abs/2612.08082

Brynjolfsson, E., Chandar, B., & Chen, R. (2025). *Canaries in the coal mine? Six facts about the recent employment effects of artificial intelligence* [Working paper, updated 2026]. Stanford Digital Economy Lab.

Card, D., & Lemieux, T. (2001). Can falling supply explain the rising return to college for younger men? A cohort-based analysis. *The Quarterly Journal of Economics*, 116(2), 705–746. https://doi.org/10.1162/00335530151144140

Chen, J., & Roth, J. (2024). Logs with zeros? Some problems and solutions. *The Quarterly Journal of Economics*, 139(2), 891–936. https://doi.org/10.1093/qje/qjad054

Cheon, G. (2026, February). High generative-AI-exposure occupations and recent youth employment in Korea [in Korean]. *NABO Population and Employment Trends & Issues*, No. 5. National Assembly Budget Office, Republic of Korea.

Choi, S. (2015). When everyone goes to college: The causal effect of college expansion on earnings. *Social Science Research*, 50, 229–245. https://doi.org/10.1016/j.ssresearch.2014.11.014

Dingel, J. I., & Neiman, B. (2020). How many jobs can be done at home? *Journal of Public Economics*, 189, Article 104235. https://doi.org/10.1016/j.jpubeco.2020.104235

Eloundou, T., Manning, S., Mishkin, P., & Rock, D. (2024). GPTs are GPTs: Labor market impact potential of LLMs. *Science*, 384(6702), 1306–1308. https://doi.org/10.1126/science.adj0998

Emanuel, N., Harrington, E., & Pallais, A. (2026). The power of proximity to coworkers. *The Quarterly Journal of Economics*, 141(3), 1825–1870. https://doi.org/10.1093/qje/qjag027

Felten, E., Raj, M., & Seamans, R. (2021). Occupational, industry, and geographic exposure to artificial intelligence: A novel dataset and its potential uses. *Strategic Management Journal*, 42(12), 2195–2217. https://doi.org/10.1002/smj.3286

Felten, E. W., Raj, M., & Seamans, R. (2023). How will language modelers like ChatGPT affect occupations and industries? [Preprint]. *arXiv*. https://arxiv.org/abs/2303.01157

Fieller, E. C. (1954). Some problems in interval estimation. *Journal of the Royal Statistical Society: Series B (Methodological)*, 16(2), 175–185. https://doi.org/10.1111/j.2517-6161.1954.tb00159.x

Frank, M. R., Javadian Sabet, A., Simon, L., Bana, S. H., & Yu, R. (2026). *AI-exposed jobs deteriorated before ChatGPT* [Preprint]. arXiv:2601.02554v2. https://doi.org/10.48550/arXiv.2601.02554

Gmyrek, P., Berg, J., & Bescond, D. (2023). *Generative AI and jobs: A global analysis of potential effects on job quantity and quality* (ILO Working Paper No. 96). International Labour Organization. https://doi.org/10.54394/FHEM8239

Gmyrek, P., Berg, J., Kamiński, K., Konopczyński, F., Ładna, A., Nafradi, B., Rosłaniec, K., & Troszyński, M. (2025). *Generative AI and jobs: A refined global index of occupational exposure* (ILO Working Paper No. 140). International Labour Organization. https://doi.org/10.54394/HETP0387

Han, J., & Oh, S. (2025, October). *AI diffusion and declining youth employment: Focusing on seniority-biased technological change* [in Korean] (BOK Issue Note No. 2025-30). Bank of Korea.

Hosseini, S. M., & Lichtinger, G. (2025). *Generative AI as seniority-biased technological change: Evidence from U.S. résumé and job posting data* [Working paper]. Harvard University.

Humlum, A., & Vestergaard, E. (2025). *Large language models, small labor market effects* (NBER Working Paper No. 33777). National Bureau of Economic Research. https://doi.org/10.3386/w33777

Kim, H., Lee, C., & Eggleston, K. (2025). The evolution of age-friendly jobs in a rapidly ageing economy. *The Journal of the Economics of Ageing*, 31, Article 100575. https://doi.org/10.1016/j.jeoa.2025.100575

Kitagawa, E. M. (1955). Components of a difference between two rates. *Journal of the American Statistical Association*, 50(272), 1168–1194. https://doi.org/10.1080/01621459.1955.10501299

Lambert, P. J., & Schindler, Y. (2026). *The broken ladder: AI, remote work, and early-career hiring* (CEP Discussion Paper No. 2193). Centre for Economic Performance, London School of Economics. Retrieved December 10, 2026, from https://cep.lse.ac.uk/pubs/download/dp2193.pdf

Lee, K. (2024). The heterogenous effects of initial labor market conditions on entrants' careers across types of colleges. *Journal of Asian Economics*, 94, Article 101781. https://doi.org/10.1016/j.asieco.2024.101781

National Assembly Budget Office, Population Strategy Analysis Division. (2026, September). *Labor market impacts of generative AI* [in Korean] (Economic Issues Analysis No. 110). National Assembly Budget Office, Republic of Korea.

Oh, S., & Oh, Y. (2026, August). *Is declining youth employment caused by AI? Changing career ladders and policy responses* [in Korean] (BOK Issue Note No. 2026-19). Bank of Korea.

Rambachan, A., & Roth, J. (2023). A more credible approach to parallel trends. *The Review of Economic Studies*, 90(5), 2555–2591. https://doi.org/10.1093/restud/rdad018

Roth, J. (2022). Pretest with caution: Event-study estimates after testing for parallel trends. *American Economic Review: Insights*, 4(3), 305–322. https://doi.org/10.1257/aeri.20210236

Shorrocks, A. F. (2013). Decomposition procedures for distributional analysis: A unified framework based on the Shapley value. *The Journal of Economic Inequality*, 11(1), 99–126. https://doi.org/10.1007/s10888-011-9214-z

Stober, M. (2026). Underperformance without contraction: Entry-level employment and AI exposure in nationally representative data [Preprint]. *SSRN*. https://doi.org/10.2139/ssrn.7631238

Tucker, L. C. (2026). *You're (not) hired: Artificial intelligence and early career hiring in the Quarterly Workforce Indicators* (CES Working Paper No. 26-27). Center for Economic Studies, U.S. Census Bureau. Retrieved December 10, 2026, from https://www2.census.gov/library/working-papers/2026/adrm/ces/CES-WP-26-27.pdf

# Tables

**Table 1. Institutional backdrop in South Korea: cohort educational reversal (2016–2026) and formal remote-work utilization (2017–2026).**

**Panel A. Attained tertiary-degree shares by age group and sex (Local Area Labor Force Survey, %)**

| Group | Youth 2016 | Youth 2021 | Youth 2026 | Prime 2016 | Prime 2021 | Prime 2026 |
|---|---|---|---|---|---|---|
| All wage workers | 59.6 | 60.2 | 63.4 | 52.5 | 60.9 | 71.0 |
| Male wage workers | 49.3 | 51.1 | 55.4 | 57.8 | 63.6 | 71.9 |
| Female wage workers | 69.0 | 68.3 | 70.7 | 44.8 | 57.1 | 69.8 |
| All total population | 47.2 | 47.9 | 50.6 | 49.0 | 56.7 | 66.9 |
| Female total population | 55.8 | 55.5 | 58.2 | 44.5 | 54.8 | 66.9 |

**Panel B. Formal remote-work utilization among Korean wage workers (EAPS August Supplement, KSIC-11, %)**

| Year | N (wage) | Overall | Info & Comm (J) | Finance (K) | Prof & Sci (M) | Public Adm (O) |
|---|---|---|---|---|---|---|
| 2017 | 25,548 | 0.29 | 0.71 | 0.69 | 1.31 | 0.32 |
| 2018 | 25,543 | 0.40 | 1.44 | 0.41 | 0.94 | 0.84 |
| 2019 | 25,455 | 0.46 | 1.87 | 0.61 | 1.78 | 0.54 |
| 2020 | 25,137 | 2.46 | 10.63 | 5.34 | 5.29 | 4.70 |
| 2021 | 25,367 | 5.43 | 24.85 | 14.28 | 14.11 | 10.70 |
| 2022 | 25,347 | 4.40 | 20.45 | 10.26 | 12.53 | 7.75 |
| 2023 | 25,969 | 3.11 | 16.00 | 4.63 | 10.99 | 3.61 |
| 2024 | 25,794 | 2.39 | 11.75 | 4.21 | 9.18 | 1.71 |
| 2025 | 25,781 | 2.32 | 14.47 | 4.35 | 7.61 | 1.24 |
| 2026 | 25,405 | 2.29 | 14.57 | 4.86 | 7.38 | 1.54 |

*Notes:* Panel A reports weighted shares holding an attained college or university degree for youth (aged 20–29) and prime-age adults (aged 35–54) from the Local Area Labor Force Survey, where 2016 denotes the 2016H2 (October) wave, 2026 denotes the 2026H1 (April) wave, and 2021 is the two-wave calendar-year average. Panel B reports weighted shares of wage workers utilizing formal remote or telework arrangements under flexible-work programs from all ten annual waves of the Economically Active Population Survey (EAPS) August Supplement (2017–2026), harmonized strictly to KSIC-11. Independent Korean Working Conditions Survey (KWCS) benchmarks for working from home 'sometimes or more' ('almost always') are 2.50% (1.01%) in 2020 and 3.75% (1.42%) in 2023.

**Table 2. Exact symmetric age-headcount decomposition of youth employment share changes per SD of baseline AI exposure (percentage points).**

| Specification and component | AI coef. (SE) | AI p-value | AI 95% CI | DN coef. (SE) |
| --- | --- | --- | --- | --- |
| **Panel A. Recent window: 2023–2026H1 vs. 2021–2022 (G = 154 occupations, N = 1,644 occupation-waves)** | | | | |
| AI only: Observed youth share change | $-1.08^{***}$ (0.23) | <0.001 | [−1.54, −0.62] | — |
| AI only: Youth headcount contribution ($\Delta s^Y$) | +0.11 (0.28) | 0.699 | [−0.45, +0.67] | — |
| AI only: Prime-age headcount contribution ($\Delta s^P$) | $-1.19^{***}$ (0.20) | <0.001 | [−1.59, −0.79] | — |
| AI + Teleworkability (DN): Observed youth share change | $-1.03^{***}$ (0.38) | 0.008 | [−1.78, −0.28] | −0.06 (0.37) |
| AI + Teleworkability (DN): Youth headcount contribution ($\Delta s^Y$) | +0.35 (0.46) | 0.442 | [−0.55, +1.25] | −0.30 (0.47) |
| AI + Teleworkability (DN): Prime-age headcount contribution ($\Delta s^P$) | $-1.38^{***}$ (0.40) | <0.001 | [−2.16, −0.60] | +0.23 (0.44) |
| **Panel B. Long-horizon window: 2024–2026H1 vs. 2018–2019 (G = 155 occupations, N = 1,352 occupation-waves)** | | | | |
| AI only: Observed youth share change | $-2.11^{***}$ (0.63) | 0.001 | [−3.36, −0.87] | — |
| AI only: Youth headcount contribution ($\Delta s^Y$) | −0.14 (0.56) | 0.799 | [−1.25, +0.97] | — |
| AI only: Prime-age headcount contribution ($\Delta s^P$) | $-1.97^{***}$ (0.40) | <0.001 | [−2.76, −1.18] | — |
| AI + Teleworkability (DN): Observed youth share change | $-2.35^{**}$ (0.98) | 0.017 | [−4.28, −0.42] | +0.29 (0.78) |
| AI + Teleworkability (DN): Youth headcount contribution ($\Delta s^Y$) | −0.18 (0.93) | 0.843 | [−2.03, +1.66] | +0.05 (0.95) |
| AI + Teleworkability (DN): Prime-age headcount contribution ($\Delta s^P$) | $-2.16^{**}$ (0.87) | 0.014 | [−3.88, −0.45] | +0.24 (1.01) |

*Notes:* Occupation-by-wave regressions (Eq. 2) on the common strictly positive sample weighted by fixed 2018–2019 total wage employment, with occupation and wave FE and three-digit occupation-clustered SEs. Uses exact symmetric two-factor Shapley decomposition of $Y/(Y + P)$ (Eq. 3); Observed = $\Delta s^Y + \Delta s^P$. Baseline AI exposure is standardized Eloundou et al. (2024) human-rated beta (flat crosswalk); DN is Dingel and Neiman (2020) teleworkability. Cross-index sensitivity (branch-average Eloundou and ILO 2025) is reported in Appendix Table A.12. *** $p < 0.01$, ** $p < 0.05$, * $p < 0.10$.

**Table 3. Demographic and attained-education standardization of log employment and youth shares (baseline Eloundou AI exposure).**

| Outcome variable | Observed (SE) | Observed 95% CI | Predicted (SE) | Residual (SE) | Pred./Obs. |
|---|---|---|---|---|---|
| **Panel A. Recent window (2023–2026H1 vs. 2021–2022) — AI only (G = 154)** | | | | | |
| $100 \times \log(P)$ | $+7.93^{***}$ (1.38) | [+5.21, +10.65] | $+5.66^{***}$ (0.52) | $+2.27^{*}$ (1.22) | 71.4% |
| $100 \times \log(Y)$ | +0.42 (1.96) | [−3.46, +4.30] | $+2.27^{***}$ (0.21) | −1.85 (1.94) | n.a. |
| $100 \times \log(Y / P)$ | $-7.51^{***}$ (1.59) | [−10.65, −4.37] | $-3.39^{***}$ (0.39) | $-4.12^{***}$ (1.51) | 45.2% |
| $100 \times Y/(Y + P)$ (pp) | $-1.08^{***}$ (0.23) | [−1.54, −0.62] | $-0.58^{***}$ (0.07) | $-0.50^{**}$ (0.22) | 54.1% |
| **Panel B. Recent window (2023–2026H1 vs. 2021–2022) — Joint AI + DN, AI coef. (G = 154)** | | | | | |
| $100 \times \log(P)$ | $+9.43^{***}$ (2.30) | [+4.89, +13.97] | $+3.59^{***}$ (1.22) | $+5.84^{***}$ (1.80) | 38.1% |
| $100 \times \log(Y)$ | +3.89 (3.03) | [−2.10, +9.87] | $+1.45^{**}$ (0.61) | +2.44 (2.78) | n.a. |
| $100 \times \log(Y / P)$ | $-5.54^{**}$ (2.57) | [−10.61, −0.47] | $-2.14^{***}$ (0.76) | −3.40 (2.58) | 38.6% |
| $100 \times Y/(Y + P)$ (pp) | $-1.03^{***}$ (0.38) | [−1.78, −0.28] | $-0.38^{**}$ (0.15) | $-0.65^{*}$ (0.39) | 36.5% |
| **Panel C. Long horizon (2024–2026H1 vs. 2018–2019) — AI only (G = 155)** | | | | | |
| $100 \times \log(P)$ | $+12.18^{***}$ (2.40) | [+7.43, +16.93] | $+8.83^{***}$ (0.88) | +3.35 (2.19) | 72.5% |
| $100 \times \log(Y)$ | −0.85 (3.67) | [−8.11, +6.41] | $+2.23^{***}$ (0.32) | −3.08 (3.69) | n.a. |
| $100 \times \log(Y / P)$ | $-13.03^{***}$ (3.36) | [−19.66, −6.40] | $-6.60^{***}$ (0.77) | $-6.43^{**}$ (3.25) | 50.7% |
| $100 \times Y/(Y + P)$ (pp) | $-2.11^{***}$ (0.63) | [−3.36, −0.87] | $-1.05^{***}$ (0.13) | $-1.06^{*}$ (0.61) | 49.7% |
| **Panel D. Long horizon (2024–2026H1 vs. 2018–2019) — Joint AI + DN, AI coef. (G = 155)** | | | | | |
| $100 \times \log(P)$ | $+14.88^{***}$ (4.27) | [+6.44, +23.31] | $+5.23^{**}$ (2.05) | $+9.65^{***}$ (3.63) | 35.1% |
| $100 \times \log(Y)$ | +3.24 (5.38) | [−7.38, +13.86] | +1.14 (0.88) | +2.10 (5.09) | n.a. |
| $100 \times \log(Y / P)$ | $-11.64^{**}$ (5.10) | [−21.72, −1.55] | $-4.09^{***}$ (1.53) | −7.55 (5.05) | 35.1% |
| $100 \times Y/(Y + P)$ (pp) | $-2.35^{**}$ (0.98) | [−4.28, −0.42] | $-0.60^{**}$ (0.30) | $-1.75^{*}$ (0.94) | 25.4% |
| **Panel E. Benchmark without education (sex × age only) — Recent window, AI only (G = 154)** | | | | | |
| $100 \times \log(P)$ | $+7.93^{***}$ (1.38) | [+5.21, +10.65] | $-0.33^{***}$ (0.06) | $+8.26^{***}$ (1.41) | −4.1% |
| $100 \times \log(Y)$ | +0.42 (1.96) | [−3.46, +4.30] | $+0.54^{***}$ (0.08) | −0.12 (1.97) | n.a. |
| $100 \times \log(Y / P)$ | $-7.51^{***}$ (1.59) | [−10.65, −4.37] | $+0.87^{***}$ (0.10) | $-8.38^{***}$ (1.64) | −11.6% |
| $100 \times Y/(Y + P)$ (pp) | $-1.08^{***}$ (0.23) | [−1.54, −0.62] | $+0.09^{***}$ (0.03) | $-1.17^{***}$ (0.24) | −8.7% |

*Notes:* $Y$ and $P$ denote youth and prime-age headcounts, respectively. Each panel ends with the youth share in percentage points. Occupation-by-wave regressions weighted by fixed 2018–2019 total wage employment on the common strictly positive sample (recent window: G = 154, N = 1,644; long-horizon window: G = 155, N = 1,352), with three-digit occupation-clustered SEs. Predicted outcomes hold 2018–2019 conditional occupational wage-employment probabilities fixed within sex × five-year age × attained-education cells (Panels A–D) or sex × five-year age cells only (Panel E) and apply realized national population counts (Eq. 4). Conditional Fieller 95% CIs for prime-age Pred./Obs. ratios are [54.3%, 102.8%] (Panel A), [16.6%, 62.4%] (Panel B), [52.9%, 112.7%] (Panel C), and [10.6%, 69.0%] (Panel D). In the long-horizon window without education (omitted for brevity), predicted $100 \times \log(P)$ is $-1.13^{***}$ (0.19). Cross-index sensitivity (branch-average Eloundou and ILO 2025) appears in Appendix Table A.12. *** $p < 0.01$, ** $p < 0.05$, * $p < 0.10$.

**Table 4. Full 163-occupation youth-share standardization: conditional Fieller intervals and Shapley sex-by-age decomposition.**

**Panel A. Full 163-occupation youth-share standardization and conditional Fieller 95% confidence intervals (pp)**

| Window and specification | Observed | Predicted | Residual (SE) | Pred./Obs. | Fieller 95% CI |
|---|---|---|---|---|---|
| Recent (23–26H1 vs. 21–22): Attained edu, AI only | −1.06 | −0.58 | $-0.48^{**}$ (0.22) | 54.4% | [37.2%, 92.3%] |
| Recent (23–26H1 vs. 21–22): Attained edu, Joint (AI) | −1.06 | −0.39 | $-0.67^{*}$ (0.38) | 36.6% | [8.8%, 123.1%] |
| Recent (23–26H1 vs. 21–22): 4-cat edu, AI only | −1.06 | −0.58 | $-0.48^{**}$ (0.21) | 54.8% | [38.6%, 90.2%] |
| Recent (23–26H1 vs. 21–22): Sex × age only, AI only | −1.06 | +0.10 | $-1.16^{***}$ (0.23) | −9.3% | [−18.2%, −4.0%] |
| Recent (23–26H1 vs. 21–22): Sex × age only, Joint (AI) | −1.06 | −0.01 | $-1.05^{***}$ (0.40) | 1.0% | [−12.9%, 25.9%] |
| Long-horizon (24–26H1 vs. 18–19): Attained edu, AI only | −2.09 | −1.05 | $-1.05^{*}$ (0.60) | 50.0% | [31.0%, 116.3%] |
| Long-horizon (24–26H1 vs. 18–19): Attained edu, Joint (AI) | −2.38 | −0.60 | $-1.77^{*}$ (0.93) | 25.4% | [1.0%, 112.0%] |
| Long-horizon (24–26H1 vs. 18–19): 4-cat edu, AI only | −2.09 | −1.18 | −0.91 (0.59) | 56.6% | [36.0%, 129.9%] |
| Long-horizon (24–26H1 vs. 18–19): Sex × age only, AI only | −2.09 | +0.37 | $-2.46^{***}$ (0.66) | −17.7% | [−35.8%, −12.3%] |
| Long-horizon (24–26H1 vs. 18–19): Sex × age only, Joint (AI) | −2.38 | +0.24 | $-2.61^{**}$ (1.05) | −9.9% | [−32.1%, 2.3%] |

**Panel B. Exact Shapley decomposition of the educational upgrading shift by sex and age group (period DiD difference, full sample through 2026H1, pp)**

| Window and model | Prime male | Prime female | Young male | Young female | Total shift |
|---|---|---|---|---|---|
| Recent window — AI only | −0.488 | −0.444 | +0.182 | +0.076 | −0.674 |
| Recent window — Joint (AI) | −0.460 | −0.096 | +0.150 | +0.029 | −0.378 |
| Long-horizon window — AI only | −0.742 | −0.813 | +0.090 | +0.048 | −1.417 |
| Long-horizon window — Joint (AI) | −0.717 | −0.201 | +0.062 | +0.015 | −0.841 |

*Notes:* Occupation-by-wave regressions across all 163 civilian occupations (recent window: $N = 1,791$; long-horizon window: $N = 1,465$), weighted by fixed 2018–2019 total wage employment. Conditional Fieller (1954) 95% confidence intervals treat 2018–2019 baseline probabilities as fixed and use occupation-clustered covariance of observed and predicted AI gradients. Panel B decomposes the net educational-upgrading shift (predicted attained-education DiD minus sex-and-age-only DiD) symmetrically across all $4! = 24$ activation orders of four binary-sex-by-age groups (prime-age 35–54; young 20–29). *** $p < 0.01$, ** $p < 0.05$, * $p < 0.10$.

**Table 5. Identification sensitivity to education controls, coding definitions, crosswalks, and recent-tenure weighting (recent window: 2023–2026H1 vs. 2021–2022).**

**Panel A. Cell-level youth-share sensitivity to controls, education coding, and crosswalks (current headcount weights, G = 159–163)**

| Specification | AI only (SE) | Joint AI (SE) | Joint DN (SE) | AI = DN p |
|---|---|---|---|---|
| Stock: S0 (Occ + Wave FE), Eloundou + DN | $-0.81^{***}$ (0.22) | $-0.78^{**}$ (0.38) | −0.04 (0.38) | 0.311 |
| Stock: S5 (Ind×Edu×Sex×Wave FE), 3-cat attained | $-0.47^{**}$ (0.19) | −0.28 (0.30) | −0.25 (0.34) | 0.957 |
| Stock: S5, 4-cat edu (non-completers separated) | −0.18 (0.17) | +0.03 (0.30) | −0.28 (0.34) | 0.613 |
| Stock: S5, highest attended program level | −0.11 (0.18) | +0.09 (0.35) | −0.27 (0.37) | 0.600 |
| Stock: S5, completed graduates only | −0.25 (0.16) | −0.05 (0.33) | −0.27 (0.36) | 0.743 |
| Stock: S5, 3-cat attained, branch-average crosswalk | $-0.40^{**}$ (0.17) | −0.07 (0.25) | $-0.49^{*}$ (0.29) | 0.407 |
| Stock: S5, 3-cat attained, ILO 2025 index (G = 159) | $-0.63^{***}$ (0.19) | $-0.56^{**}$ (0.26) | −0.11 (0.30) | 0.387 |
| Stock: S5, 3-cat attained, Felten LM index | $-0.60^{***}$ (0.20) | −0.56 (0.38) | −0.05 (0.39) | 0.489 |
| Recent tenure (≤12m): S5, 3-cat attained, El + DN | $-0.79^{*}$ (0.41) | −0.12 (0.60) | −0.93 (0.68) | 0.499 |
| Recent tenure (≤12m): S5, 4-cat edu, El + DN | −0.40 (0.40) | +0.33 (0.59) | −1.01 (0.67) | 0.257 |

**Panel B. Stacked occupation-clustered Wald test: 4-category education minus 3-category attained coding (S5, G = 163)**

| Outcome and parameter | 3-cat attained | 4-cat edu | Diff (SE) | Diff p-value |
|---|---|---|---|---|
| Stock — AI only (ΔAI) | −0.472 | −0.181 | $+0.29^{***}$ (0.05) | $<0.001$ |
| Stock — Joint (ΔAI) | −0.281 | +0.033 | $+0.31^{***}$ (0.07) | $<0.001$ |
| Stock — Joint (ΔDN) | −0.249 | −0.279 | −0.03 (0.06) | 0.620 |
| Recent tenure — AI only (ΔAI) | −0.794 | −0.402 | $+0.39^{***}$ (0.09) | $<0.001$ |
| Recent tenure — Joint (ΔAI) | −0.121 | +0.327 | $+0.45^{***}$ (0.13) | $<0.001$ |
| Recent tenure — Joint (ΔDN) | −0.931 | −1.011 | −0.08 (0.15) | 0.584 |

**Panel C. Recent-tenure (≤12m) weighting sensitivity on identical 162-occupation sample (S0, N = 1,734)**

| Weighting scheme | AI only (SE) | Joint AI (SE) | Joint DN (SE) | AI = DN p |
|---|---|---|---|---|
| Fixed 2018–2019 total employment | $-1.53^{***}$ (0.35) | $-1.53^{**}$ (0.68) | −0.00 (0.67) | 0.242 |
| Fixed 2018–2019 recent-tenure count | $-1.36^{***}$ (0.30) | −0.70 (0.62) | −0.82 (0.61) | 0.924 |
| Current-wave recent-tenure count | $-1.25^{***}$ (0.28) | −0.68 (0.60) | −0.70 (0.62) | 0.989 |

*Notes:* Panels A and B use occupation × industry × sex × education × wave cells weighted by current-wave youth+prime-age headcounts (or current recent-tenure headcounts for recent-tenure regressions), clustered on three-digit occupation. Panel C is a separate occupation-wave design comparing three weighting schemes on the identical 162 occupations with positive recent-tenure counts (S0). Companion long-horizon results appear in Appendix Tables A.3–A.4. *** $p < 0.01$, ** $p < 0.05$, * $p < 0.10$.

**Table 6. Twenty-wave event-study joint Wald tests and parametric structural break tests around 2023H1 (2016H2–2026H1).**

**Panel A. Twenty-wave event-study joint Wald F-tests (cell-level S5, 3-cat attained, three-digit clustering G = 163; parentheses report p-values)**

| Outcome and reference base | Pre Both F (p) | Pre AI F (p) | Pre DN F (p) | Post 23–25 Both F (p) | N cells |
|---|---|---|---|---|---|
| Stock — Base: single 2022H2 | 2.78 (<0.001) | 0.98 (0.466) | 2.10 (0.019) | 1.26 (0.246) | 83,719 |
| Stock — Base: true 2021–22 4-wave avg | 2.54 (0.001) | 0.68 (0.722) | 1.82 (0.068) | 1.37 (0.186) | 83,719 |
| Stock — Drop 2022H2 (base: 2022H1) | 2.99 (<0.001) | 1.03 (0.419) | 2.26 (0.014) | 1.31 (0.218) | 79,336 |
| Recent tenure (≤12m) — Base: single 2022H2 | 2.32 (0.001) | 2.18 (0.015) | 1.06 (0.395) | 1.68 (0.075) | 51,689 |
| Recent tenure (≤12m) — Base: true 2021–22 4-wave avg | 1.98 (0.014) | 1.58 (0.124) | 1.07 (0.384) | 1.83 (0.047) | 51,689 |
| Recent tenure (≤12m) — Drop 2022H2 (base: 2022H1) | 2.39 (0.001) | 2.14 (0.020) | 1.00 (0.448) | 1.66 (0.080) | 49,069 |

**Panel B. Parametric level break and linear slope kink tests at 2023H1 (Eq. 6, 3-cat attained, G = 163; parentheses report SEs)**

| Outcome and specification | AI level $\theta_2^{AI}$ (SE) | DN level $\theta_2^{DN}$ (SE) | AI kink $\theta_3^{AI}$ (SE) | DN kink $\theta_3^{DN}$ (SE) | Break p (AI \| All4) |
|---|---|---|---|---|---|
| Stock — S0 (Occ + Wave FE) | +0.30 (0.35) | +0.12 (0.36) | −0.05 (0.22) | −0.06 (0.24) | 0.699 \| 0.596 |
| Stock — S5 (Ind×Edu×Sex×Wave FE) | +0.46 (0.35) | −0.09 (0.37) | −0.06 (0.18) | −0.31 (0.20) | 0.426 \| 0.118 |
| Recent tenure — S0 (Occ + Wave FE) | −0.07 (0.86) | +0.31 (0.86) | +0.43 (0.33) | −0.39 (0.37) | 0.433 \| 0.749 |
| Recent tenure — S5 (Ind×Edu×Sex×Wave FE) | +0.39 (0.90) | −0.14 (0.88) | +0.48 (0.31) | $-0.85^{**}$ (0.39) | 0.105 \| 0.105 |

*Notes:* Cell-level regressions (Eqs. 5–6; $N = 83,719$ stock cells and $N = 51,689$ recent-tenure cells across all 20 waves, or $N = 79,336$ and $N = 49,069$ when dropping 2022H2) weighted by current-wave headcounts with three-digit occupation-clustered SEs ($G = 163$). Pre-2023 parallel-trend tests also reject under two-digit clustering ($G = 56$, Appendix Table A.5), whereas post-2023–2025 joint Wald tests are cluster-sensitive (stock p = 0.032–0.043 and recent-tenure p = 0.027–0.036 under $G = 56$). Panel B reports all four break parameters above pre-existing linear exposure trends alongside joint Wald p-values for AI break terms ($\theta_2^{AI} = \theta_3^{AI} = 0$) and all four break terms (All4). *** $p < 0.01$, ** $p < 0.05$, * $p < 0.10$.

**Table 7.** **Youth shares and incumbent wage-worker headcounts in nine iconic AI-exposed occupations (2021–2022 vs. 2024–2026H1).**

| Occupation (KSCO-8) | Eloundou \| DN | All: Y share (%) | All: Youth (10k) | All: Prime (10k) | 4yr+: Y share (%) | 4yr+: Youth (10k) | 4yr+: Prime (10k) |
|---|---|---|---|---|---|---|---|
| 222 Computer systems & software prof. | 0.58 \| 1.00 | 32.9 → 29.2 | 9.14 → 9.85 | 18.62 → 23.92 | 28.5 → 27.1 | 6.29 → 7.57 | 15.74 → 20.41 |
| 224 Data professionals | 0.60 \| 1.00 | 41.7 → 29.6 | 0.62 → 0.60 | 0.87 → 1.44 | 38.1 → 27.0 | 0.48 → 0.48 | 0.78 → 1.31 |
| 225 Info. system & web operators | 0.61 \| 1.00 | 23.6 → 23.7 | 1.33 → 1.50 | 4.29 → 4.81 | 21.1 → 21.9 | 0.88 → 1.06 | 3.29 → 3.78 |
| 291 Writers & media professionals | 0.71 \| 0.86 | 31.4 → 24.2 | 1.36 → 1.15 | 2.97 → 3.62 | 28.1 → 23.6 | 1.00 → 0.94 | 2.55 → 3.05 |
| 295 Designers | 0.38 \| 0.86 | 49.6 → 40.8 | 7.17 → 6.44 | 7.29 → 9.33 | 46.7 → 39.8 | 4.11 → 4.33 | 4.68 → 6.55 |
| 331 Accounting & bookkeeping clerks | 0.41 \| 0.75 | 23.8 → 19.0 | 13.92 → 10.75 | 44.58 → 45.93 | 26.4 → 20.8 | 6.20 → 5.35 | 17.29 → 20.32 |
| 340 Finance clerks | 0.52 \| 0.65 | 21.3 → 16.9 | 4.93 → 3.83 | 18.25 → 18.82 | 21.6 → 15.9 | 3.40 → 2.65 | 12.33 → 13.99 |
| 351 Legal & audit clerks | 0.42 \| 0.75 | 18.2 → 14.5 | 1.00 → 0.80 | 4.51 → 4.73 | 15.5 → 14.1 | 0.62 → 0.60 | 3.39 → 3.65 |
| 362 Customer counseling & monitoring | 0.66 \| 0.50 | 31.0 → 27.1 | 4.77 → 3.89 | 10.59 → 10.48 | 23.6 → 25.8 | 1.27 → 1.51 | 4.12 → 4.35 |

*Notes:* Semiannual average weighted incumbent wage-worker headcounts (in tens of thousands) and youth shares $100 \times Y/(Y + P)$ comparing 2021–2022 (4 waves) with 2024–2026H1 (5 waves). '4yr+' restricts to wage workers holding an attained four-year university or graduate degree.

# Appendix A. Supplementary tables

**Table A.1. Summary statistics of occupational exposure indices across 163 civilian KSCO-8 occupations.**

| Exposure / characteristic | N occ. | Mean | SD | P10 | Median | P90 |
|---|---|---|---|---|---|---|
| Eloundou et al. (2024) human beta (flat) | 163 | 0.284 | 0.183 | 0.061 | 0.281 | 0.525 |
| Eloundou et al. (2024) human beta (branch-average) | 163 | 0.282 | 0.183 | 0.061 | 0.265 | 0.536 |
| ILO (2025) refined GenAI index (ISCO-08) | 159 | 0.299 | 0.128 | 0.150 | 0.275 | 0.501 |
| Felten et al. (2023) Language Modeling exposure | 163 | −0.014 | 0.857 | −1.065 | −0.014 | 1.137 |
| Dingel & Neiman (2020) teleworkability (flat) | 163 | 0.355 | 0.379 | 0.000 | 0.200 | 0.963 |
| Dingel & Neiman (2020) teleworkability (branch-average) | 163 | 0.353 | 0.380 | 0.000 | 0.183 | 0.970 |
| Dingel & Neiman (2020) BLS-weighted teleworkability | 163 | 0.335 | 0.382 | 0.000 | 0.132 | 0.968 |
| Indirect EAPS remote-work proxy (2021–2022) | 163 | 0.054 | 0.065 | 0.002 | 0.016 | 0.142 |
| Indirect EAPS remote-work proxy (2024–2025) | 163 | 0.026 | 0.036 | 0.000 | 0.003 | 0.075 |
| KWCS 7th (2023) home work 'sometimes+' (n = 160 matched) | 160 | 0.039 | 0.057 | 0.000 | 0.024 | 0.095 |
| Baseline 2018–2019 attained tertiary share | 163 | 0.610 | 0.295 | 0.221 | 0.604 | 0.978 |

*Notes:* Unweighted summary statistics across civilian three-digit KSCO-8 occupations. Indirect EAPS remote-work proxies combine 2021–2022 (and 2024–2025) EAPS industry × major-occupation utilization rates with baseline occupation industry shares. For KWCS 7th wave (2023), 160 occupations match, of which 25 have sparse cell sizes (1–10 wage workers) and 3 occupations are unmatched (total sparse/missing flag = 28).

**Table A.2. Employment-weighted correlation matrix across exposure indices and baseline tertiary intensity (common sample of 156 occupations).**

| Variable | El (flat) | El (br.) | ILO25 | Felten | DN (flat) | DN (br.) | WFH 21–22 | KWCS7 | Col 18–19 |
|---|---|---|---|---|---|---|---|---|---|
| El (flat) | 1.000 | 0.985 | 0.875 | 0.908 | 0.820 | 0.749 | 0.742 | 0.369 | 0.749 |
| El (br.) | 0.985 | 1.000 | 0.876 | 0.893 | 0.786 | 0.739 | 0.745 | 0.350 | 0.750 |
| ILO25 | 0.875 | 0.876 | 1.000 | 0.816 | 0.709 | 0.670 | 0.697 | 0.206 | 0.604 |
| Felten | 0.908 | 0.893 | 0.816 | 1.000 | 0.855 | 0.805 | 0.684 | 0.395 | 0.792 |
| DN (flat) | 0.820 | 0.786 | 0.709 | 0.855 | 1.000 | 0.944 | 0.696 | 0.469 | 0.694 |
| DN (br.) | 0.749 | 0.739 | 0.670 | 0.805 | 0.944 | 1.000 | 0.668 | 0.419 | 0.661 |
| WFH21-22 | 0.742 | 0.745 | 0.697 | 0.684 | 0.696 | 0.668 | 1.000 | 0.429 | 0.764 |
| KWCS7 | 0.369 | 0.350 | 0.206 | 0.395 | 0.469 | 0.419 | 0.429 | 1.000 | 0.356 |
| Col18-19 | 0.749 | 0.750 | 0.604 | 0.792 | 0.694 | 0.661 | 0.764 | 0.356 | 1.000 |

*Notes:* Computed on the common complete-case sample of 156 civilian KSCO-8 occupations with non-missing values across all exposure variables, weighted by fixed 2018–2019 total wage employment. WFH21-22 is the indirect occupation-level proxy combining 2021–2022 EAPS industry × major-occupation utilization rates with baseline occupation industry shares.

**Table A.3. Long-horizon window (2024–2026H1 vs. 2018–2019) horse race and education-coding Wald tests.**

**Panel A. Cell-level youth-share sensitivity across controls, education codings, and crosswalks**

| Specification | AI only (SE) | Joint AI (SE) | Joint DN (SE) | AI = DN p |
|---|---|---|---|---|
| Stock: S0, Eloundou + DN | $-1.61^{***}$ (0.57) | $-1.82^{**}$ (0.87) | +0.25 (0.78) | 0.185 |
| Stock: S5, 3-cat attained | −0.56 (0.43) | −1.01 (0.62) | +0.59 (0.58) | 0.156 |
| Stock: S5, 4-cat edu (non-completers sep.) | −0.23 (0.36) | −0.59 (0.58) | +0.47 (0.58) | 0.341 |
| Stock: S5, highest attended program level | −0.01 (0.38) | −0.34 (0.63) | +0.43 (0.63) | 0.523 |
| Stock: S5, completed graduates only | −0.23 (0.35) | −0.58 (0.57) | +0.46 (0.58) | 0.346 |
| Stock: S5, 3-cat attained, branch-average | −0.51 (0.41) | −0.59 (0.52) | +0.12 (0.51) | 0.442 |
| Stock: S5, 3-cat attained, ILO 2025 | $-0.73^{*}$ (0.44) | $-1.09^{**}$ (0.50) | +0.55 (0.46) | 0.052 |
| Recent tenure: S5, 3-cat attained | $-1.23^{*}$ (0.73) | $-1.80^{*}$ (1.00) | +0.78 (0.93) | 0.152 |
| Recent tenure: S5, 4-cat edu | −0.69 (0.64) | −1.02 (0.91) | +0.46 (0.91) | 0.384 |

**Panel B. Stacked occupation-clustered Wald test: 4-category education minus 3-category attained (S5, G = 163)**

| Outcome and parameter | 3-cat attained | 4-cat edu | Diff (SE) | Diff p-value |
|---|---|---|---|---|
| Stock — AI only (ΔAI) | −0.559 | −0.228 | $+0.33^{***}$ (0.11) | 0.002 |
| Stock — Joint (ΔAI) | −1.012 | −0.590 | $+0.42^{**}$ (0.17) | 0.013 |
| Recent tenure — AI only (ΔAI) | −1.232 | −0.694 | $+0.54^{***}$ (0.18) | 0.003 |
| Recent tenure — Joint (ΔAI) | −1.797 | −1.024 | $+0.77^{**}$ (0.34) | 0.026 |

*Notes:* Companion to Table 5 for the long-horizon window (cell-level regressions weighted by current-wave headcounts, three-digit occupation-clustered SEs). *** $p < 0.01$, ** $p < 0.05$, * $p < 0.10$.

**Table A.4. Recent-tenure (≤12 months) weighting sensitivity in the long-horizon window (2024–2026H1 vs. 2018–2019, G = 162, N = 1,418).**

| Weighting scheme | AI only (SE) | Joint AI (SE) | Joint DN (SE) | AI = DN p |
|---|---|---|---|---|
| Fixed 2018–2019 total employment | $-2.22^{**}$ (0.86) | $-2.23^{*}$ (1.33) | +0.02 (1.12) | 0.330 |
| Fixed 2018–2019 recent-tenure count | $-2.53^{***}$ (0.91) | −2.33 (1.48) | −0.25 (1.21) | 0.415 |
| Current-wave recent-tenure count | $-2.38^{**}$ (0.93) | −2.29 (1.45) | −0.12 (1.17) | 0.381 |

*Notes:* Identical 162-occupation sample with positive recent-tenure observations (S0 specification). Companion to Table 5 Panel C. *** $p < 0.01$, ** $p < 0.05$, * $p < 0.10$.

**Table A.5. Event-study joint Wald tests under coarser two-digit occupation clustering (G = 56 clusters, cell-level S5, 3-cat attained).**

| Outcome and base | Pre Both F (p) | Pre AI F (p) | Pre DN F (p) | Post 23–25 Both F (p) |
|---|---|---|---|---|
| Stock — Base: single 2022H2 | 4.12 (<0.001) | 1.18 (0.320) | 2.24 (0.022) | 1.99 (0.043) |
| Stock — Base: true 2021–22 avg | 3.80 (<0.001) | 0.71 (0.695) | 1.65 (0.124) | 2.09 (0.032) |
| Stock — Drop 2022H2 (base 2022H1) | 3.72 (<0.001) | 1.26 (0.270) | 2.13 (0.033) | 2.03 (0.039) |
| Recent tenure — Base: single 2022H2 | 5.63 (<0.001) | 3.91 (<0.001) | 1.25 (0.273) | 2.17 (0.027) |
| Recent tenure — Base: true 2021–22 avg | 3.41 (<0.001) | 2.65 (0.013) | 0.83 (0.595) | 2.15 (0.028) |
| Recent tenure — Drop 2022H2 (base 2022H1) | 5.05 (<0.001) | 3.92 (<0.001) | 1.02 (0.442) | 2.05 (0.036) |

*Notes:* Re-estimates Table 6 Panel A clustering standard errors at the two-digit KSCO-8 level ($G = 56$). Pre-2023 parallel-trend tests reject consistently across both clustering levels, whereas post-2023–2025 joint Wald tests become significant at the 5% level under two-digit clustering (stock $p$ = 0.032–0.043; recent tenure $p$ = 0.027–0.036).

**Table A.6. Twenty-wave continuity and sample-redesign audit of the Local Area Labor Force Survey (2016H2–2026H1).**

| Wave | Raw N | Pop Y (M) | Pop P (M) | Pop Y (%) | WW Y (M) | WW P (M) | WW Y (%) | WW Att. Col (%) |
|---|---|---|---|---|---|---|---|---|
| 2016H2 | 389,703 | 6.31 | 16.71 | 27.42 | 3.48 | 9.74 | 26.32 | 54.35 |
| 2017H1 | 386,746 | 6.35 | 16.72 | 27.52 | 3.44 | 9.79 | 25.99 | 56.44 |
| 2017H2 | 389,059 | 6.37 | 16.69 | 27.63 | 3.43 | 9.81 | 25.92 | 56.02 |
| 2018H1 | 387,795 | 6.38 | 16.63 | 27.72 | 3.42 | 9.78 | 25.91 | 58.18 |
| 2018H2 | 387,379 | 6.40 | 16.60 | 27.83 | 3.49 | 9.79 | 26.30 | 57.59 |
| 2019H1 | 383,463 | 6.44 | 16.59 | 27.96 | 3.44 | 9.79 | 26.00 | 59.21 |
| 2019H2 | 380,685 | 6.46 | 16.53 | 28.10 | 3.58 | 9.88 | 26.60 | 58.76 |
| 2020H1 | 379,988 | 6.46 | 16.44 | 28.19 | 3.29 | 9.56 | 25.60 | 60.36 |
| 2020H2 | 377,352 | 6.45 | 16.36 | 28.28 | 3.37 | 9.61 | 25.97 | 59.92 |
| 2021H1 | 435,770 | 6.48 | 16.29 | 28.47 | 3.41 | 9.69 | 26.02 | 60.64 |
| 2021H2 | 431,235 | 6.42 | 16.20 | 28.39 | 3.53 | 9.76 | 26.55 | 60.77 |
| 2022H1 | 425,439 | 6.37 | 16.09 | 28.36 | 3.60 | 9.84 | 26.77 | 61.37 |
| 2022H2 | 413,194 | 6.26 | 15.98 | 28.16 | 3.55 | 9.78 | 26.63 | 62.19 |
| 2023H1 | 412,988 | 6.17 | 15.85 | 28.03 | 3.48 | 9.80 | 26.22 | 63.71 |
| 2023H2 | 411,205 | 6.07 | 15.71 | 27.87 | 3.49 | 9.80 | 26.23 | 64.08 |
| 2024H1 | 407,553 | 5.97 | 15.57 | 27.70 | 3.43 | 9.79 | 25.92 | 65.40 |
| 2024H2 | 406,366 | 5.85 | 15.44 | 27.47 | 3.33 | 9.74 | 25.46 | 65.68 |
| 2025H1 | 403,875 | 5.76 | 15.33 | 27.32 | 3.27 | 9.76 | 25.10 | 67.46 |
| 2025H2 | 403,831 | 5.64 | 15.21 | 27.07 | 3.21 | 9.73 | 24.79 | 67.60 |
| 2026H1 | 400,798 | 5.56 | 15.09 | 26.92 | 3.08 | 9.62 | 24.28 | 69.13 |

*Notes:* Weighted population (Pop) and civilian wage-worker (WW) counts in millions for youth (Y, 20–29) and prime-age (P, 35–54), youth shares (%), and combined attained tertiary share (%) across all 20 semiannual waves (8,014,424 raw records).

**Table A.7. Supplementary standardization checks: all 163 occupations via log(1+x) and four-category education coding.**

| Specification | Prime Obs (SE) | Prime Pred (SE) | Prime Pred/Obs | Youth Obs (SE) |
|---|---|---|---|---|
| Recent window, AI only — all 163 occs log(1+x) | $+7.92^{***}$ (1.37) | $+5.74^{***}$ (0.53) | 72.5% | +2.81 (2.40) |
| Recent window, Joint (AI) — all 163 occs log(1+x) | $+9.34^{***}$ (2.28) | $+3.53^{***}$ (1.20) | 37.8% | +0.68 (3.67) |
| Long-horizon window, AI only — all 163 occs log(1+x) | $+12.13^{***}$ (2.38) | $+8.93^{***}$ (0.89) | 73.6% | −0.34 (3.72) |
| Long-horizon window, Joint (AI) — all 163 occs log(1+x) | $+14.86^{***}$ (4.25) | $+5.17^{**}$ (2.03) | 34.8% | +1.80 (5.41) |
| Recent window, AI only — 4-cat edu common positive (154) | $+7.93^{***}$ (1.38) | $+6.00^{***}$ (0.54) | 75.7% | +0.42 (1.96) |
| Recent window, Joint (AI) — 4-cat edu common positive (154) | $+9.43^{***}$ (2.30) | $+3.93^{***}$ (1.25) | 41.6% | +3.89 (3.03) |

*Notes:* Companion to Table 3. Following Chen and Roth (2024), log(1+x) regressions across all 163 occupations are reported strictly as supplementary checks due to scale dependence at zero. *** $p < 0.01$, ** $p < 0.05$, * $p < 0.10$.

**Table A.8. Sensitivity of youth-share standardization to baseline sorting years and regression weights (recent window, 3-cat attained).**

| Base years | Weighting scheme | AI-only Obs | AI-only Pred | AI-only % | Joint Obs | Joint Pred | Joint % |
|---|---|---|---|---|---|---|---|
| 2017-2018 | Fixed 2018–2019 emp. | −1.06 | −0.57 | 54.2% | −1.06 | −0.39 | 36.9% |
| 2017-2018 | Equal weights | −0.77 | −0.51 | 66.0% | −0.77 | −0.52 | 67.7% |
| 2017-2018 | Current-wave stock | −0.81 | −0.53 | 65.3% | −0.78 | −0.37 | 47.1% |
| 2018-2019 | Fixed 2018–2019 emp. | −1.06 | −0.58 | 54.4% | −1.06 | −0.39 | 36.6% |
| 2018-2019 | Equal weights | −0.77 | −0.50 | 64.7% | −0.77 | −0.48 | 61.9% |
| 2018-2019 | Current-wave stock | −0.81 | −0.53 | 65.8% | −0.78 | −0.36 | 46.5% |
| 2019 | Fixed 2018–2019 emp. | −1.06 | −0.58 | 54.6% | −1.06 | −0.39 | 36.8% |
| 2019 | Equal weights | −0.77 | −0.48 | 62.1% | −0.77 | −0.40 | 52.3% |
| 2019 | Current-wave stock | −0.81 | −0.54 | 66.1% | −0.78 | −0.36 | 46.2% |

*Notes:* Explained ratios under fixed 2018–2019 employment weights remain within 54.2%–54.6% (AI-only) and 36.6%–36.9% (joint) across baseline sorting periods.

**Table A.9. Common-sample within-education log employment and four-year college interaction tests.**

**Panel A. Common-sample within-education log employment (3-cat attained, recent and long-horizon windows)**

| Window, scope, and outcome | AI only (SE) | AI only 95% CI | Joint AI (SE) | Joint DN (SE) |
| --- | --- | --- | --- | --- |
| Recent, Pooled Occ×Edu FE: 100 × log(Y) | −2.09 (1.83) | [−5.70, +1.51] | +1.25 (2.25) | $−4.29^{**}$ (2.08) |
| Recent, Pooled Occ×Edu FE: 100 × log(P) | $+1.87^{*}$ (1.11) | [−0.32, +4.07] | $+4.89^{***}$ (1.55) | $−3.87^{**}$ (1.59) |
| Recent, Pooled Occ×Edu FE: 100 × log(Y/P) | $−3.97^{***}$ (1.32) | [−6.58, −1.36] | $−3.65^{*}$ (2.00) | −0.41 (2.01) |
| Recent, 4-year university+ only: 100 × log(Y) | −0.32 (1.83) | [−3.93, +3.29] | +3.16 (2.66) | $−4.28^{*}$ (2.43) |
| Recent, 4-year university+ only: 100 × log(P) | −0.41 (1.26) | [−2.89, +2.07] | $+2.98^{*}$ (1.62) | $−4.17^{**}$ (1.62) |
| Recent, 4-year university+ only: 100 × log(Y/P) | +0.09 (1.66) | [−3.19, +3.38] | +0.18 (2.59) | −0.11 (2.23) |
| Long-horizon, Pooled Occ×Edu FE: 100 × log(Y) | −3.14 (3.67) | [−10.38, +4.11] | +1.89 (4.88) | −6.44 (4.74) |
| Long-horizon, Pooled Occ×Edu FE: 100 × log(P) | +1.43 (1.94) | [−2.39, +5.25] | $+7.17^{**}$ (3.35) | $−7.36^{*}$ (3.85) |
| Long-horizon, Pooled Occ×Edu FE: 100 × log(Y/P) | −4.57 (3.13) | [−10.75, +1.62] | −5.29 (4.58) | +0.93 (4.21) |
| Long-horizon, 4-year university+ only: 100 × log(Y) | −2.24 (4.20) | [−10.54, +6.07] | +7.96 (6.28) | $−12.52^{**}$ (5.98) |
| Long-horizon, 4-year university+ only: 100 × log(P) | $−4.16^{*}$ (2.41) | [−8.92, +0.59] | +2.62 (3.04) | $−8.33^{**}$ (3.20) |
| Long-horizon, 4-year university+ only: 100 × log(Y/P) | +1.93 (2.91) | [−3.82, +7.67] | +5.33 (5.03) | −4.19 (4.67) |

**Panel B. Interaction test: four-year university+ versus lower attained education (recent window, relative log employment)**

| Sample and model | G | Lower edu AI (SE) | 4yr+ minus Lower (SE) | Diff p-value |
| --- | --- | --- | --- | --- |
| Strictly positive cells, log(Y/P) — AI only | 158 | $−6.21^{***}$ (1.77) | $+6.30^{**}$ (2.49) | 0.013 |
| Strictly positive cells, log(Y/P) — Joint (AI) | 158 | −5.26 (3.18) | +5.44 (4.14) | 0.191 |
| All 163 occs, log(1+Y)−log(1+P) — AI only | 163 | $−6.59^{***}$ (1.83) | $+8.37^{***}$ (2.97) | 0.005 |
| All 163 occs, log(1+Y)−log(1+P) — Joint (AI) | 163 | $−5.76^{*}$ (3.25) | +2.68 (4.94) | 0.587 |

*Notes:* Occupation-by-attained-education cell regressions on strictly positive common samples ($G = 158$ pooled; $G = 157$ four-year university+ only). *** $p < 0.01$, ** $p < 0.05$, * $p < 0.10$.

**Table A.10. Year-over-year April-wave audit (2023H1 through 2026H1, three-digit occupation clustering).**

| Outcome, comparison, and AI index | AI only (SE) | Joint AI (SE) | Joint DN (SE) |
| --- | --- | --- | --- |
| Stock: 2023H1 vs. 2022H1 (Eloundou) | −0.07 (0.26) | +0.27 (0.41) | −0.44 (0.44) |
| Stock: 2023H1 vs. 2022H1 (ILO 2025) | −0.34 (0.30) | −0.33 (0.43) | −0.01 (0.41) |
| Stock: 2024H1 vs. 2023H1 (Eloundou) | −0.25 (0.31) | −0.17 (0.40) | −0.11 (0.44) |
| Stock: 2024H1 vs. 2023H1 (ILO 2025) | −0.18 (0.33) | −0.02 (0.36) | −0.24 (0.37) |
| Stock: 2025H1 vs. 2024H1 (Eloundou) | −0.35 (0.29) | −0.52 (0.40) | +0.22 (0.42) |
| Stock: 2025H1 vs. 2024H1 (ILO 2025) | $-0.50^{*}$ (0.25) | $-0.68^{**}$ (0.34) | +0.28 (0.40) |
| Stock: 2026H1 vs. 2025H1 (Eloundou) | $-0.54^{*}$ (0.29) | +0.09 (0.41) | $-0.82^{**}$ (0.38) |
| Stock: 2026H1 vs. 2025H1 (ILO 2025) | $-0.48^{*}$ (0.26) | +0.04 (0.30) | $-0.79^{**}$ (0.31) |
| Recent tenure: 2023H1 vs. 2022H1 (Eloundou) | −0.71 (0.52) | −0.89 (0.84) | +0.25 (0.81) |
| Recent tenure: 2023H1 vs. 2022H1 (ILO 2025) | $-1.20^{**}$ (0.48) | $-1.75^{**}$ (0.83) | +0.88 (0.84) |
| Recent tenure: 2024H1 vs. 2023H1 (Eloundou) | +0.12 (0.60) | $+1.41^{**}$ (0.61) | $-1.79^{***}$ (0.66) |
| Recent tenure: 2024H1 vs. 2023H1 (ILO 2025) | +0.53 (0.58) | $+1.82^{***}$ (0.58) | $-2.07^{***}$ (0.66) |
| Recent tenure: 2025H1 vs. 2024H1 (Eloundou) | +0.39 (0.70) | −0.08 (1.03) | +0.66 (1.15) |
| Recent tenure: 2025H1 vs. 2024H1 (ILO 2025) | +0.34 (0.63) | −0.00 (0.82) | +0.56 (1.02) |
| Recent tenure: 2026H1 vs. 2025H1 (Eloundou) | $-2.03^{***}$ (0.72) | −1.09 (1.09) | −1.31 (1.19) |
| Recent tenure: 2026H1 vs. 2025H1 (ILO 2025) | $-2.49^{***}$ (0.76) | $-2.04^{**}$ (0.86) | −0.74 (0.90) |

*Notes:* Year-over-year single-wave differences comparing consecutive April waves to evaluate the terminal 2026H1 wave relative to earlier single-wave fluctuations. *** $p < 0.01$, ** $p < 0.05$, * $p < 0.10$.

**Table A.11. Outside-margin labor market outcomes across 12 college major fields (graduates aged 22–29 vs. 35–54, 2019H1–2026H1).**

**Panel A. Youth (22–29) minus prime-age (35–54) graduate gap changes (2024–2026H1 minus 2021–2022, pp)**

| College major field | AI exp. | DN exp. | ΔEmp (Y−P) | ΔReg (Y−P) | ΔUnem (Y−P) | ΔRest (Y−P) |
| --- | --- | --- | --- | --- | --- | --- |
| 04 Social sci. & journalism | 0.428 | 0.632 | +3.56 | +0.47 | −0.93 | −0.81 |
| 05 Business, admin. & law | 0.407 | 0.581 | −2.00 | −3.86 | +0.06 | +1.20 |
| 03 Humanities | 0.398 | 0.647 | +0.04 | +0.36 | −1.91 | +0.58 |
| 06 Natural sci., math & stats | 0.397 | 0.588 | +2.42 | −1.79 | −1.65 | +1.43 |
| 07 ICT | 0.383 | 0.549 | −3.15 | −5.41 | −1.45 | +1.81 |
| 11 Welfare | 0.364 | 0.548 | −1.37 | −1.84 | −0.19 | +1.01 |
| 02 Arts | 0.351 | 0.578 | −4.79 | −6.10 | −0.10 | +1.14 |
| 01 Education | 0.348 | 0.750 | +0.41 | −1.23 | −0.57 | −0.38 |
| 08 Engineering & constr. | 0.339 | 0.417 | −0.69 | −1.09 | −0.09 | +0.74 |
| 09 Agriculture & vet. | 0.335 | 0.408 | +6.85 | +1.17 | −0.79 | −1.16 |
| 10 Health | 0.322 | 0.216 | −1.66 | −3.72 | +0.82 | +0.02 |
| 12 Services | 0.307 | 0.377 | −2.11 | −0.10 | −0.41 | −0.02 |

**Panel B. 12-major DiD controlling for pre-2023 major remote-work proxy (recent window: 2023–2026H1 vs. 2021–2022)**

| DiD outcome (N = 12) | AI only | AI only p | Joint AI | Joint AI p | Pre-WFH AI | Pre-WFH p |
| --- | --- | --- | --- | --- | --- | --- |
| Employment gap | +0.43 | 0.376 | +0.58 | 0.447 | +0.48 | 0.517 |
| Regular-job gap | −0.28 | 0.645 | −0.42 | 0.596 | −0.28 | 0.749 |
| Unemployment gap | −0.37 | 0.128 | −0.16 | 0.532 | −0.24 | 0.396 |
| Resting-reason gap | +0.26 | 0.113 | +0.30 | 0.226 | +0.13 | 0.519 |

*Notes:* Local Area Labor Force Survey waves 2019H1–2026H1 (15 waves with major codes), covering college graduates aged 22–29 versus prime-age graduates aged 35–54. 'Resting' (swieosseum) denotes one specific reported reason for labor-force inactivity. For 07 ICT, the youth resting rate itself rose by +2.33 pp (from 5.59% to 7.92%), corresponding to the +1.81 pp change in the youth-minus-prime resting gap shown in Panel A. None of the 12-major DiD coefficients reach 5% significance.

**Table A.12. Sensitivity of core age-headcount decompositions (Table 2) and prime-age log-employment standardization (Table 3) across crosswalks and alternative AI indices (16 specifications).**

| Model and AI measure | G | Obs. sh | $\Delta s^Y$ | $\Delta s^P$ (p) | Obs. ln P | Pred. ln P | Pred./Obs. | Cond. Fieller 95% CI |
|---|---|---|---|---|---|---|---|---|
| **Panel A. Recent window: 2023–2026H1 vs. 2021–2022 (N = 1,644 for G = 154; N = 1,600 for G = 150)** | | | | | | | | |
| AI only: Eloundou flat | 154 | −1.08 | +0.11 | −1.19 (<0.001) | +7.93 | +5.66 | 71.4% | [54.3%, 102.8%] |
| AI only: Eloundou branch-avg | 154 | −1.03 | +0.13 | −1.16 (<0.001) | +7.81 | +5.66 | 72.5% | [54.8%, 104.4%] |
| AI only: ILO 2025 | 150 | −1.17 | −0.11 | −1.06 (<0.001) | +7.90 | +4.34 | 55.0% | [41.0%, 75.5%] |
| AI only: Eloundou flat (ILO supp.) | 150 | −1.12 | +0.12 | −1.24 (<0.001) | +8.25 | +5.74 | 69.6% | [53.2%, 99.1%] |
| AI + DN: Eloundou flat | 154 | −1.03 | +0.35 | −1.38 (<0.001) | +9.43 | +3.59 | 38.1% | [16.6%, 62.4%] |
| AI + DN: Eloundou branch-avg | 154 | −0.78 | +0.34 | −1.12 (0.002) | +7.71 | +4.06 | 52.7% | [32.1%, 93.4%] |
| AI + DN: ILO 2025 | 150 | −1.01 | −0.19 | −0.82 (0.011) | +7.33 | +0.86 | 11.7% | [−25.1%, 33.1%] |
| AI + DN: Eloundou flat (ILO supp.) | 150 | −1.06 | +0.42 | −1.48 (<0.001) | +10.03 | +3.70 | 36.9% | [16.0%, 59.2%] |
| **Panel B. Long-horizon window: 2024–2026H1 vs. 2018–2019 (N = 1,352 for G = 155; N = 1,316 for G = 151)** | | | | | | | | |
| AI only: Eloundou flat | 155 | −2.11 | −0.14 | −1.97 (<0.001) | +12.18 | +8.83 | 72.5% | [52.9%, 112.7%] |
| AI only: Eloundou branch-avg | 155 | −2.07 | −0.20 | −1.87 (<0.001) | +11.75 | +8.79 | 74.8% | [53.8%, 117.8%] |
| AI only: ILO 2025 | 151 | −2.08 | −0.49 | −1.59 (<0.001) | +11.41 | +6.52 | 57.1% | [37.0%, 92.9%] |
| AI only: Eloundou flat (ILO supp.) | 151 | −2.20 | −0.12 | −2.08 (<0.001) | +12.86 | +8.95 | 69.6% | [51.4%, 105.1%] |
| AI + DN: Eloundou flat | 155 | −2.35 | −0.18 | −2.16 (0.014) | +14.88 | +5.23 | 35.1% | [10.6%, 69.0%] |
| AI + DN: Eloundou branch-avg | 155 | −1.90 | −0.42 | −1.48 (0.056) | +10.46 | +6.09 | 58.2% | [29.8%, 208.7%] |
| AI + DN: ILO 2025 | 151 | −1.76 | −0.84 | −0.92 (0.169) | +9.75 | +0.59 | 6.0% | [−53.0%, 40.1%] |
| AI + DN: Eloundou flat (ILO supp.) | 151 | −2.43 | −0.09 | −2.34 (0.009) | +15.94 | +5.39 | 33.8% | [10.2%, 63.7%] |

*Notes:* Re-estimates Tables 2 and 3 directly from raw microdata (3-cat attained education, common strictly positive sample, fixed 2018–2019 total wage employment weights, three-digit occupation-clustered SEs) across four AI-measure/crosswalk combinations: Eloundou flat + DN flat; Eloundou branch-average + DN branch-average; native ISCO-08 ILO 2025 + DN flat; and Eloundou flat + DN flat restricted to the exact ILO occupation support (G = 150 in Panel A; G = 151 in Panel B). Conditional Fieller 95% confidence intervals treat 2018–2019 conditional probabilities as fixed. In the recent window (Panel A), the prime-age headcount contribution $\Delta s^P$ is negative and statistically significant across all eight specifications, whereas the prime-age log-employment ratio reproduced by demographic-educational shifts varies substantially across AI indices once teleworkability is controlled for.